\documentclass[11pt,a4paper]{article}
\usepackage[margin=25mm]{geometry}
\usepackage[T1]{fontenc}
\usepackage[utf8]{inputenc}
\usepackage{newtxtext,newtxmath}
\usepackage{microtype}
\usepackage{graphicx,fontawesome5}
\usepackage{pdfpages}
\usepackage{flafter}
\usepackage{placeins}
\usepackage{algorithm}
\floatstyle{plain}
\restylefloat{algorithm}
\usepackage{booktabs}
\usepackage{array}
\DeclareUnicodeCharacter{2265}{\ensuremath{\geq}}
\usepackage{siunitx}
\usepackage{amsmath}
\usepackage[super,sort&compress]{natbib}
\usepackage[labelfont=bf,font=small]{caption}
\usepackage[table]{xcolor}
\usepackage[colorlinks,linkcolor=black,citecolor=blue!60!black,urlcolor=blue!60!black]{hyperref}
\hypersetup{pdftitle={Reusable skills for EEG analysis with AI agents},pdfauthor={Dengzhe Hou}}

\providecommand{\eprint}[2][]{\url{https://arxiv.org/abs/#2}}
\usepackage{lineno}
\graphicspath{{figures/}}
\newcommand{\extendedrecords}{\href{https://github.com/dengzhe-hou/Auto-EEG-Analysis/blob/539d76d1f03fd88c8afb036c76aed0c6d053c7df/paper-support/extended-records-20261109/README.md}{repository extended records}}

\newcommand{\analysisdetails}{\href{https://github.com/dengzhe-hou/Auto-EEG-Analysis/blob/6175cd2557c9f0332f2aa5344034a5310d8a0928/paper-support/analysis-details-20261109/README.md}{repository analysis records}}

\newcommand{\repositorymethods}{\href{https://github.com/dengzhe-hou/Auto-EEG-Analysis/blob/02d654cd27478bccc1d394827d02fb0e7deff2b2/paper-support/methods-reproduction-20261117/README.md}{repository methods and reproduction records}}
\newcommand{\skillevidence}{\href{https://github.com/dengzhe-hou/Auto-EEG-Analysis/blob/02d654cd27478bccc1d394827d02fb0e7deff2b2/paper-support/methods-reproduction-20261117/skill-evidence.csv}{repository skill-evidence table}}


\newcommand{\uV}{\si{\micro\volt}}

\newcommand{\mne}{MNE-Python}
\newcommand{\eeglab}{EEGLAB}
\newcommand{\fieldtrip}{FieldTrip}

\title{Reusable skills for EEG analysis with AI agents}
\author{Dengzhe Hou$^{1,2,*}$\\[4pt]
\small $^{1}$Graduate School of Information Sciences, Tohoku University, Sendai, 980-8579, Japan\\
\small $^{2}$Unprecedented-scale Data Analytics Center, Tohoku University, Sendai, 980-8578, Japan\\
\small $^{*}$dengzhe.hou.a5@tohoku.ac.jp\\[4pt]
\small \href{https://github.com/dengzhe-hou/Auto-EEG-Analysis}{\pdfliteral direct{/Span << /ActualText () >> BDC}\faGithub\pdfliteral direct{EMC}\,GitHub} \textperiodcentered{} \href{https://dengzhe-hou.github.io/Auto-EEG-Analysis/}{\pdfliteral direct{/Span << /ActualText () >> BDC}\faHome\pdfliteral direct{EMC}\,Homepage} \textperiodcentered{} \href{https://doi.org/10.5281/zenodo.25829722}{\pdfliteral direct{/Span << /ActualText () >> BDC}\faDatabase\pdfliteral direct{EMC}\,Zenodo}}
\date{}

\begin{document}
\maketitle

\begin{abstract}
AI agents can write and run electroencephalography (EEG) analyses, but a plausible result can hide a wrong event code, time window or averaging rule. We present Automated EEG Analysis, an open library of reusable skills and recipes that agents use to turn researcher-approved plans into replayable scripts and methods text. We tested the calculations and their use by an agent separately. Participant-level amplitudes closely matched a reference pipeline that shares numerical kernels. They also matched an independent toolbox in tests without trial rejection, once filter conventions were aligned. On familiar task types applied to additional recordings, one language model (Claude Haiku 5.5) returned the expected results in 299 of 300 sessions with the library and 272 of 300 without it. Packaging tested analysis steps as reusable skills can therefore make AI-run EEG analyses more reliable on specified tasks. Researchers can hand the computation to an agent, keep the scientific decisions themselves, and leave scripts that others can rerun and check.
\end{abstract}
\section{Introduction}

A researcher reusing public electroencephalography (EEG) data may ask how the brain responds to an unexpected word. A second researcher can download the same recording yet obtain a different answer by treating the prime as the target, changing the voltage reference or omitting one sample from the baseline. The event-related potential (ERP) depends on all three decisions. A reusable result therefore needs a path back to the source recording, the events and the exact calculation.

OpenNeuro, the Open Science Framework (OSF), PhysioNet and the Neuroelectromagnetic Data Archive and Tools Resource (NEMAR) make recordings available for such analyses. The Brain Imaging Data Structure (BIDS) organizes signals and metadata \citep{Pernet2019}. The Committee on Best Practices in Data Analysis and Sharing in Magnetoencephalography and Electroencephalography (COBIDAS-MEEG) and the Agreed Reporting Template for EEG Methodology help authors document the choices made after download \citep{Pernet2020,Soskic2025}. Readers still need to know how those choices translate into executable operations.

Researchers can script analyses in \mne{}, \eeglab{} and \fieldtrip{} \citep{Gramfort2013,DelormeMakeig2004,Oostenveld2011}. PREP, HAPPE and Automagic automate preprocessing \citep{BigdelyShamlo2015,GabardDurnam2018,Pedroni2019}, and DISCOVER-EEG extracts features from resting data \citep{GilAvila2023}. General-purpose coding agents driven by large language models can adapt such software to a written plan \citep{Zhang2025AgentSkills}. Agent Skills distribute instructions alongside scripts and references \citep{Zhang2025AgentSkills,Kassis2026ScientificAgentSkills,Ai2026SciVisAgentSkills}. Their utility varies across tasks and models \citep{Li2026SkillsBench}. A script that runs can still select the wrong trials or implement a different estimator.

Existing tools supply the computations. Automated EEG Analysis (AEA) adds the tested instructions, required choices and output checks that an agent needs to apply them to an approved plan. We developed AEA to connect repository data to verifiable outputs. Its 22 skills describe operations and checks, and 10 recipes combine them for specific paradigms. Researchers approve the scientific choices. The supported ERP workflow writes BIDS Derivatives with a source digital object identifier (DOI), records how the files were generated and checks their structure. Replayable scripts and COBIDAS-MEEG methods text let a reader trace measurements back to the analysis plan.

We ask how closely different implementations agree when the plan is fixed, and how reliably a general-purpose coding agent can execute the resource. Recorded workflows show where researchers intervened. Numerical comparisons and sensitivity analyses separate software differences from changes in the measurement itself. Paired sessions on real recordings test delivery under fixed plans. A model-free comparison identifies which requests a single command can already handle and where an agent must write or combine code.
\section{Results}

\subsection{Skills and recipes}
\label{sec:skill-design}

AEA separates operations that recur across studies from decisions specific to a paradigm (Figs.~\ref*{fig:overview} and \ref*{fig:resources}). Each skill lists its inputs, required choices, outputs and checks. The recipes specify contrasts and the channels and times over which to measure them.

For instance, the semantic N400 recipe specifies unrelated minus related targets at CPz, Cz and Pz over 300--500\,ms. The ERP skill receives cleaned epochs, computes the contrast and saves participant averages for group analysis. Figure~\ref*{fig:overview}e shows a fixed tutorial without independent component analysis (ICA). Shading denotes one standard error of the mean (SEM).

\begingroup
\setlength{\intextsep}{2pt plus 2pt minus 2pt}
\captionsetup{skip=6pt}
\begin{figure}[!htbp]
\centering
\includegraphics[width=\linewidth]{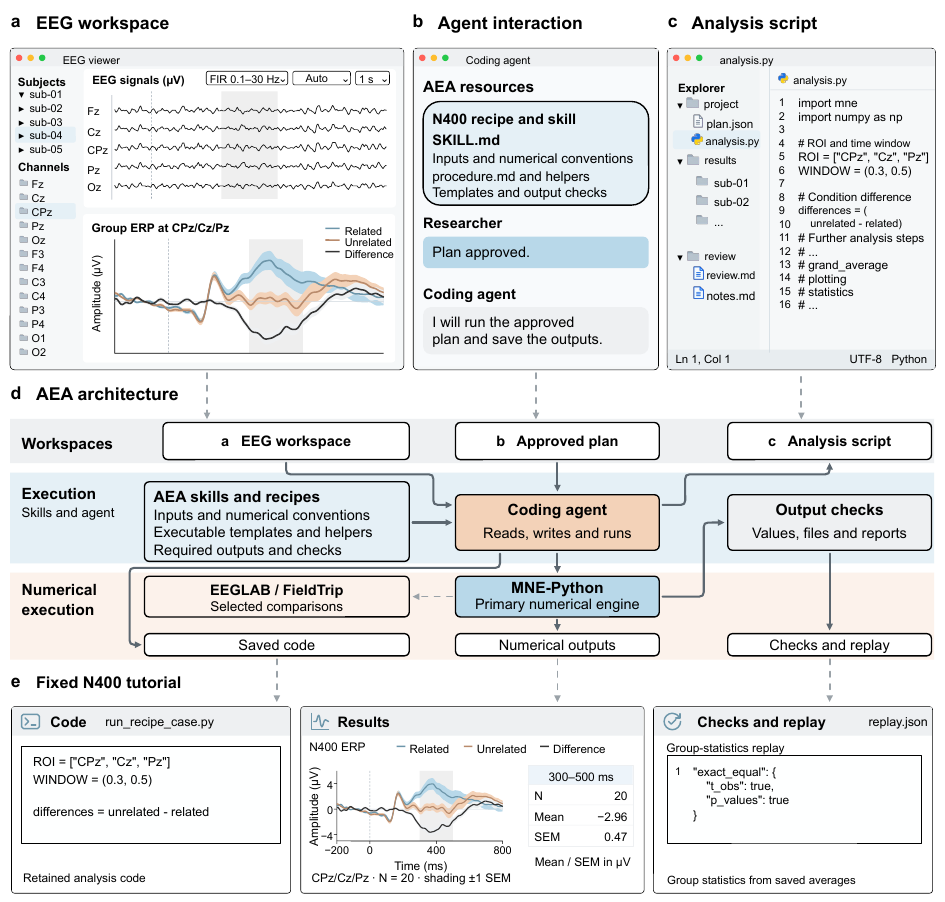}
\caption{AEA overview of 22 skills and 10 paradigm recipes. (a--c) Schematic EEG, agent and script workspaces. (d) Researcher-approved plans connect AEA resources, numerical execution, checks and replay. Solid arrows show execution, and dashed arrows show illustrative correspondence or selected toolbox comparisons. \mne{} is the primary engine, with selected \eeglab{}/\fieldtrip{} comparisons. (e) Fixed N400 tutorial without ICA or amplitude-based trial rejection. ERPs in a and e use 20 participants at CPz/Cz/Pz, with $\pm 1$ SEM shading. The grey interval and amplitude summary cover 300--500\,ms. Replay equality concerns group statistics recomputed from saved participant averages. The recorded ICA/AutoReject case appears in Fig.~\ref*{fig:n400-recorded}.}
\label{fig:overview}
\end{figure}

The supported ERP entry writes the source DOI and version in \texttt{SourceDatasets} and identifies the generating pipeline in \texttt{GeneratedBy}. Its ERP CORE example uses \texttt{10.18115/D5JW4R}. The derivatives, analysis script and validation record answer different questions about provenance, execution and file structure.

\endgroup

Supplementary Data~1 lists the evidence for each skill. Four skills have cross-toolbox evidence, one has a separate implementation check, three have behavioural checks, nine have known-input tests of selected operations and five have interface checks only. An amplitude rule that falsely flagged clean sinusoids was corrected and passed both clean and injected-fault controls.

A separate functional assessment gave Claude Haiku 5.5 three bounded tasks per skill and ran each three times. Of 198 sessions, 192 passed. Two of the six failures ended without a complete delivery, two left the analysis script empty, one returned a full event table instead of the sample indices and one applied an extra average reference. These tasks concern individual operations and do not measure how often agents complete an entire study. Supplementary Tables~S1--S6 give settings, timing and sampling analyses, delivery outcomes, costs and workflow details.

\begin{figure}[!htbp]
\centering
\makebox[\textwidth][c]{\includegraphics[width=180mm]{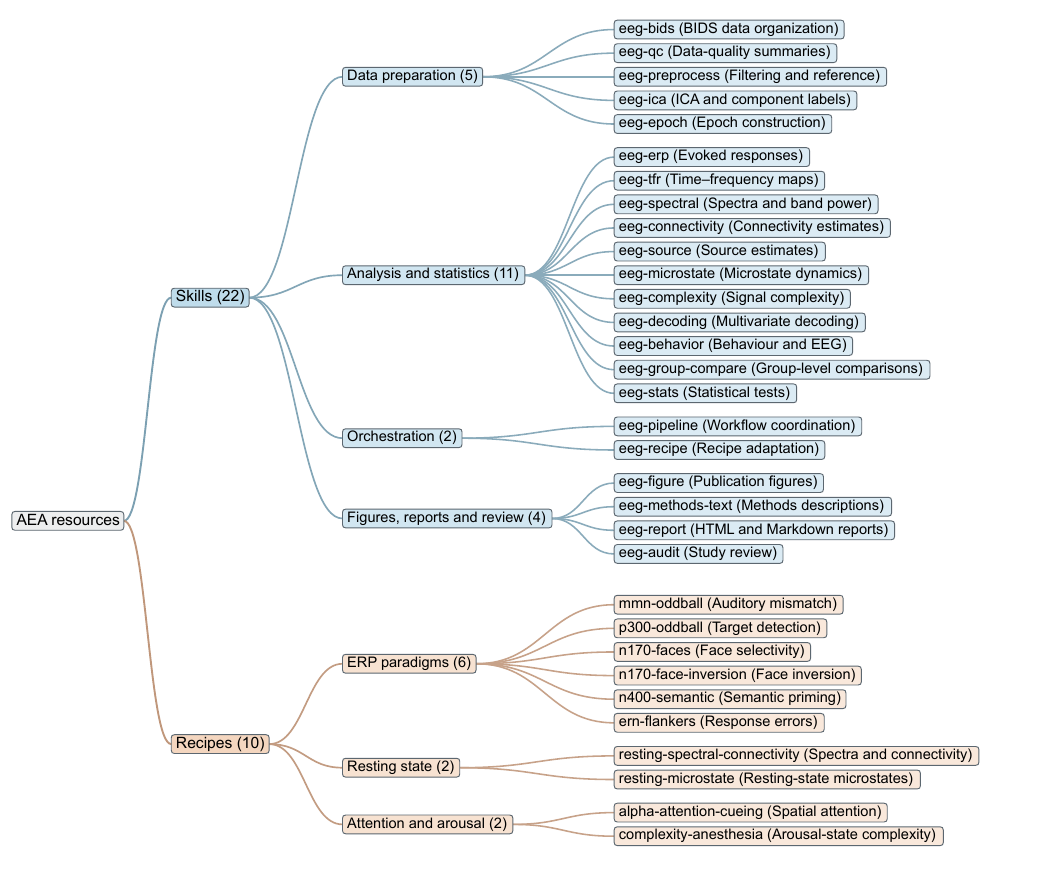}}
\caption{AEA resource inventory. Blue nodes show 22 skills, each covering one type of operation. Orange nodes show 10 recipes, each covering a complete paradigm analysis. Branches group resources by intended role. The rightmost labels give the names used in the repository, with brief descriptions.}
\label{fig:resources}
\end{figure}

\subsection{Replaying an N400 analysis}

This example tests whether an agent-run analysis can be traced from the approved plan and recomputed from raw EEG. A researcher supplied a question and data for 20 participants from the ERP Compendium of Open Resources and Experiments (ERP CORE) \citep{Kappenman2021,ERPCOREDataset}. A coding agent prepared a dataset description and analysis plan for approval. The recorded workflow used ICA and local AutoReject at 1024\,Hz (Fig.~\ref*{fig:n400-recorded}). The researcher accepted proposals for 43 ambiguous components across 13 participants without inspecting every diagnostic, excluding 18 and retaining 25. The agent had seen the recipe's published validation value.

\begingroup
\setlength{\intextsep}{6pt plus 2pt minus 2pt}
\begin{figure}[!htbp]
\centering
\includegraphics[width=\linewidth,height=0.86\textheight,keepaspectratio]{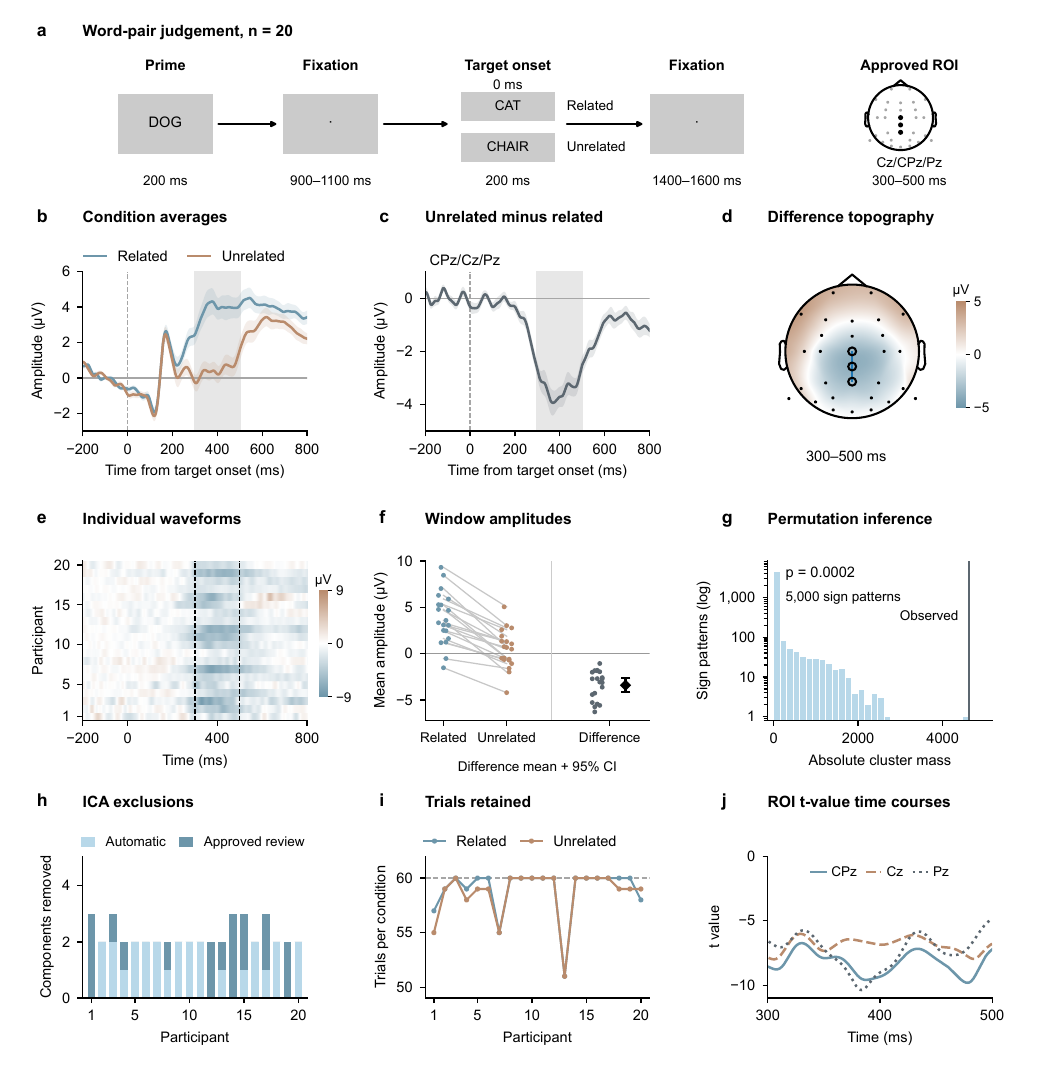}
\caption{Recorded N400 analysis in 20 participants. (a) Target words follow primes in ERP CORE \citep{Kappenman2021}. (b,c) Condition waveforms and unrelated minus related voltage at CPz/Cz/Pz. Zero marks the unshifted event code. Shading shows $\pm1$ SEM and grey bands mark 300--500\,ms. (d) Topography at 30 channels with the ROI electrodes circled. (e,f) Individual waveforms and paired amplitudes with a 95\% $t$ interval for the mean difference. Dashed lines in (e) mark 300--500\,ms. (g) Negative-tailed cluster statistic against 5,000 sign flips, with counts on a log scale. (h,i) Component exclusions and retained trials. Participant identifiers index separate observations. (j) Channel $t$ values over time.}
\label{fig:n400-recorded}
\end{figure}
\endgroup

All 20 participants contributed to the region of interest (ROI). The mean difference was $-3.39$\,\uV{} (95\% confidence interval, $-4.13$ to $-2.65$\,\uV). A negative cluster had $p=0.0002$. Three comparisons initially fell outside tolerance. Resuming 13 participants from ICA checkpoints resolved these discrepancies. A subsequent replay from raw EEG with corrected code passed all 7,517 scientific comparisons. The stored ICA solutions served only to check correspondence in that replay (Supplementary Table~S6).

The fixed tutorial retained 60 trials per condition at 256\,Hz and gave $-2.96$\,\uV{} without ICA or amplitude rejection. Two participants changed sign between workflows. Several processing choices differed, so the mean difference between workflows cannot be assigned to ICA alone. Replaying the tutorial from saved averages exactly reproduced the observed $t$ map, cluster masks, permutation distribution and $p$ values.

\subsection{Agreement across toolboxes}

Software defaults can change an ERP amplitude even when the written plan is the same, so we compared implementations before and after aligning their settings. We compared mean amplitudes for mismatch negativity (MMN), P3b, N170, error-related negativity (ERN) and N400 under the settings in Supplementary Table~S1. All comparisons in Fig.~\ref*{fig:numerical-validation} use the original event markers.

\begin{figure}[!htbp]
\centering
\makebox[\textwidth][c]{\includegraphics[width=180mm]{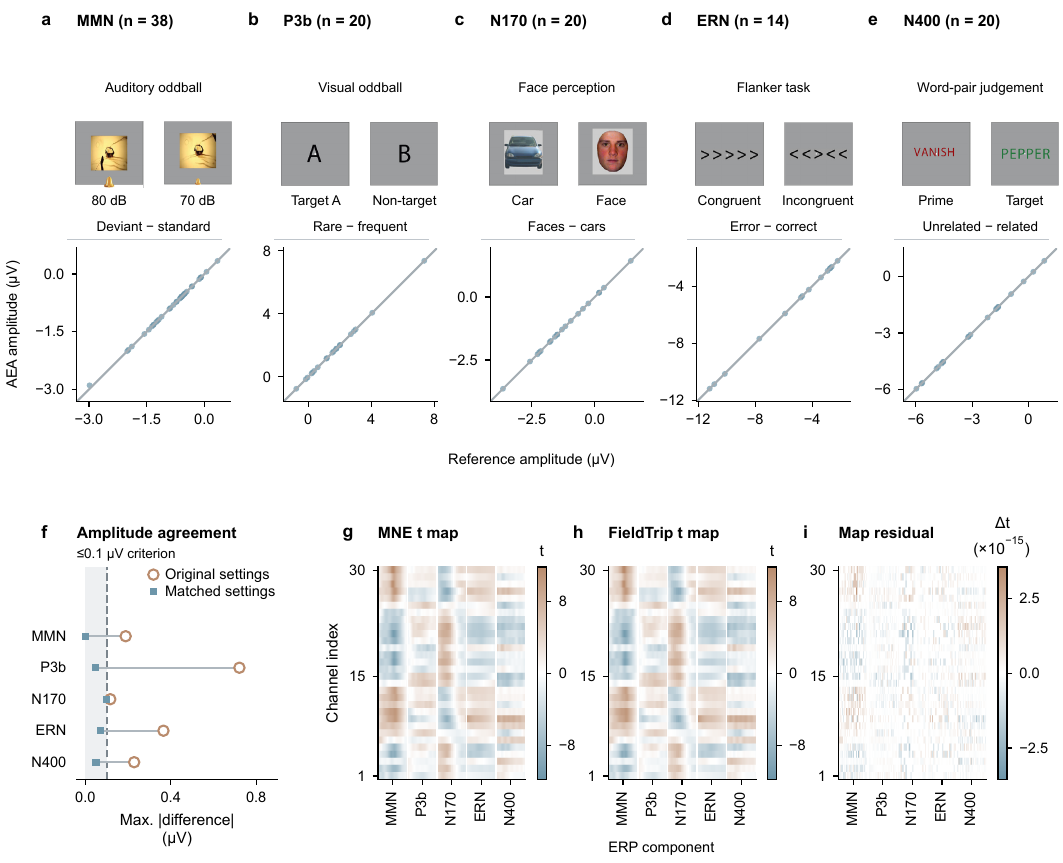}}
\caption{ERP CORE contrasts and numerical agreement. (a--e) Points compare AEA with MNE-BIDS-Pipeline for 112 shared participant--component amplitudes, and lines mark equality. Both pipelines use \mne{} kernels. The standard (80\,dB) in (a) and the car in (c) are shown first. Subtraction directions appear above each plot. ERN compares errors with correct responses at response onset. Stimuli adapted from Kappenman et al.\ \citep{Kappenman2021}, Fig.~1 (CC BY 4.0). (f) Maximum absolute differences from \fieldtrip{} before and after filter alignment. The maxima can represent different people. The dashed line marks 0.1\,\uV. MMN underwent further matching described in the text. (g--i) Observed $t$ values and residuals for shared inputs at 30 channels. Blocks have different time axes. Residuals in (i) are in units of $10^{-15}$.}
\label{fig:numerical-validation}
\end{figure}

All 112 amplitudes agreed within 0.1\,\uV{} with MNE-BIDS-Pipeline. Lin's concordance coefficient was at least 0.9997 for each component. The maximum stored difference was 0.090\,\uV. Trial identities matched for 111 comparisons. For sub-030 the AEA pipeline retained 85 MMN deviants and the reference retained 86. The reference pipeline also analysed two people excluded by the AEA trial minimum. The shared kernels limit this test to the way the pipelines combine operations.

With the initial \fieldtrip{} filter, 41 of 74 amplitudes for components without rejection fell within 0.1\,\uV. Aligning the lower transition and cutoff convention brought all 74 within tolerance. For P3b, changing the transition width alone increased the maximum difference from 0.7214 to 0.8023\,\uV. Matching the cutoff convention too reduced it to 0.0496\,\uV. For MMN, further matching of the filter, event grid and boundary handling reduced the maximum from 0.1838 to 0.000495\,\uV. All 38 shared participants then had identical retained trial identities.

With the original \eeglab{} settings, 101 of 112 amplitudes fell within the same descriptive tolerance (Supplementary Table~S1). For MMN, peak-to-peak rejection gave different trial counts for 32 of the 38 shared participants, and an absolute-voltage cutoff reduced agreement from 33 to 22 of 38. We did not align \eeglab{} further.

On shared difference waves and a common adjacency graph, 5,610 observed $t$ values differed by at most $3.55\times10^{-15}$ between \mne{} and the \fieldtrip{} analysis with an independent Octave component labeller. Cluster partitions matched exactly. This check excludes the generation of the input waves and the Monte Carlo $p$ values. An earlier threshold error changed cluster extents (Methods). Together, these comparisons show that filter definitions can matter as much as the choice of toolbox.

\subsection{Timing and reference}

The ERP CORE scripts correct a nominal 26\,ms display delay, which our main comparisons did not include. We moved visual stimulus markers for three tasks later by 26 samples at 1024\,Hz (25.39\,ms) in a separate \mne{} analysis of 20 participants. With the original 130--200\,ms window, the four-channel N170 contrast changed from $-1.181$ to $+0.320$\,\uV{} (95\% interval after the shift, $-0.513$ to $1.153$, $p=0.431$). The interval allows either sign. At PO8 the contrast changed from $-0.896$ to $+1.065$\,\uV{} ($p=0.0385$ after the shift).

The shift moved the N170 minimum to 125.00\,ms, so the original window missed it and included the following positive segment. We therefore also measured the published 110--150\,ms window \citep{Kappenman2021}. Faces then elicited more negative voltages than cars at the ROI ($-2.774$\,\uV, 19/20 negative) and PO8 ($-2.894$\,\uV, 18/20 negative; Supplementary Table~S2).

P3b remained positive and N400 negative over 300--500\,ms. With a 30-channel average reference, P3b changed from $+1.683$ to $+1.862$\,\uV{} and N400 from $-2.957$ to $-2.762$\,\uV. With P9/P10 as reference, the corresponding changes were $+3.989$ to $+4.042$ and $-7.839$ to $-7.736$\,\uV. The latter comparisons retain our electrodes and windows. Display delay and measurement window should therefore be set together, especially for early components such as N170.

\subsection{Paired agent deliveries}
\subsubsection{Additional recordings}
\label{sec:paired-validation}

We tested whether AEA helps the same model return correct and complete analyses. Haiku 5.5 worked on 100 requests from 19 previously used task families. The 20 additional EEG records came from two familiar sources, 11 from EEG During Mental Arithmetic Tasks and nine from Mumtaz 2016. The model received the same scientific plan with or without AEA. Three sessions per request per condition yielded 600 first deliveries. No researcher intervened or supplied acceptance feedback.

\begin{figure}[!htbp]
\centering
\makebox[\textwidth][c]{\includegraphics[width=180mm]{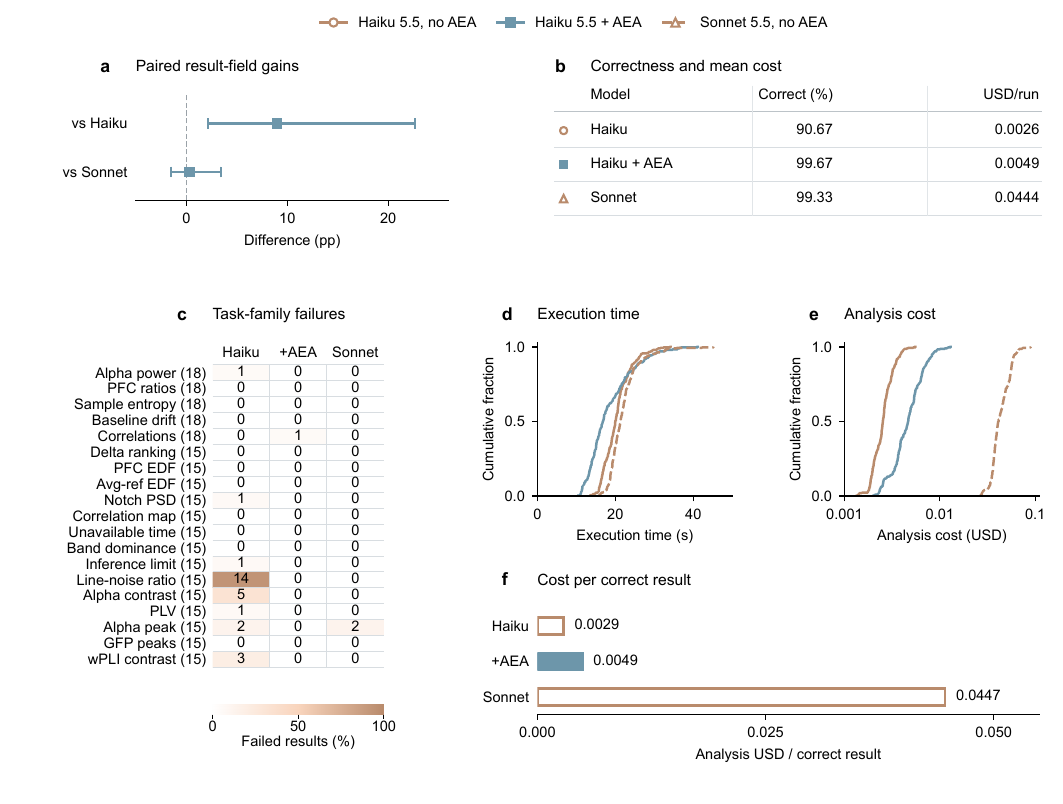}}
\caption{First-delivery results and analysis cost on 100 requests and 20 EEG records, with 300 sessions per condition. (a) Haiku with AEA minus each comparison, with approximate 95\,\% intervals allowing for variation across task families and recordings. (b) Correct result fields and mean analysis cost. (c) Failure counts in 19 task families. Parentheses give sessions per condition, and colour gives the failure percentage. (d,e) Cumulative distributions of time and cost over all sessions. (f) Total analysis cost, including failed sessions, divided by the number of correct results. Table~\ref*{tab:paired-validation} instead divides by complete deliveries. Costs are estimates from recorded usage and exclude grading.}
\label{fig:paired-deliveries}
\end{figure}

Result fields passed in 299/300 sessions with AEA and 272/300 without it, a difference of 9.00 percentage points (approximate 95\% interval allowing for variation across task families and recordings, 2.11 to 22.69, Fig.~\ref*{fig:paired-deliveries}). Of 300 pairs, 28 passed only with AEA and one only without. Among requests requiring a value, ranking or category, the counts were 209/210 and 184/210. The remaining requests tested only status and, where applicable, paths.

Complete deliveries passed in 294/300 and 248/300 sessions, a difference of 15.33 points (5.20 to 29.51, Table~\ref*{tab:paired-validation}). Five deliveries with AEA and 24 without passed the fields but failed a further check of files, evidence, report consistency or interpretation. Table~\ref*{tab:paired-validation} also lists Sonnet 5.5 without AEA, which we compare under Analysis costs.

\begin{table}[!htbp]
\centering\small
\captionsetup{labelsep=space}
\caption{First deliveries on 100 requests and 20 recordings. Each column covers 300 sessions. Costs in US dollars include failed analyses and exclude grading. Cost per complete delivery divides total estimated cost by the number passing all checks.}
\label{tab:paired-composition}
\label{tab:paired-validation}
\setlength{\tabcolsep}{6pt}
\begin{tabular}{lrrr}
\toprule
Outcome & Haiku 5.5 & Haiku 5.5 + AEA & Sonnet 5.5\\
\midrule
Result fields (primary) & 272/300 (90.7\%) & 299/300 (99.7\%) & 298/300 (99.3\%)\\
Complete delivery & 248/300 (82.7\%) & 294/300 (98.0\%) & 297/300 (99.0\%)\\
Analysis cost (US\$) & 0.782 & 1.475 & 13.314\\
Per complete delivery (US\$) & 0.00315 & 0.00502 & 0.04483\\
Thinking & Disabled & Disabled & Between tool calls\\
\bottomrule
\end{tabular}
\end{table}

\subsubsection{Concentration of failures}

We asked whether the gain was spread across tasks or came from a few of them. With AEA, 17 requests gained field passes, one lost a pass and 82 were unchanged. Across families the corresponding counts were eight, one and ten. The three repetitions gave differences of 6, 12 and 9 percentage points.

One task family accounted for 14 of 28 Haiku control field failures. For line-noise suppression (\texttt{case25}), the power spectral density (PSD) matched the reference at every frequency before and after filtering. All 14 deliveries also classified suppression correctly. They gave equal weight to nine bins from 49 to 51\,Hz, whereas trapezoidal integration gives the endpoints half weight. The plan's channel-averaging label could be read as an instruction to average bins.

Excluding this family from both arms reduced the difference to 4.56 percentage points (0.77 to 10.90). Excluding the inference limit, line-noise ratio and PLV tasks (families 24, 25 and 29) gave 4.31 points (0.16 to 11.09). Also excluding the alpha contrast tasks (family 26) gave 2.50 points ($-0.75$ to 7.95). These post hoc analyses describe dependence on task selection (Supplementary Table~S5). The gain therefore reflects consistent use of the specified calculation in a few task families more than a uniform improvement.

\subsubsection{Single-command coverage}

We asked how much of the work a single AEA command could do without a language model. The frozen \path{run_continuous_plan.py} program read the 100 structured plans. It passed objective checks for 74 requests. Of these, 59 tested numbers, ranks or categories, five tested status and paths and ten tested status alone. We could confirm complete delivery for 49 requests. Twenty required further semantic review and five required image review.

The program lacked a route for 21 requests. The same library contained helpers for individual alpha power, file export and pair ranking, but an agent had to combine them or write code. Five more requests required a correlation matrix and heatmap that the program did not deliver. A single command therefore could not match the agent, which passed 99.7\% of field checks and 98.0\% of complete checks.

Of the net gain of 27 field passes with AEA, 26 occurred among the 74 requests the program covered and one among the remaining 26. This post hoc grouping describes where the differences occurred. It cannot separate the causal contributions of the program, instructions and generated code.

\subsubsection{Analysis costs}

We asked whether adding AEA to a low-cost model is cheaper than using a more expensive one. Table~\ref*{tab:paired-validation} gives the estimated costs. Adding AEA to Haiku raised total cost by 88.7\% and cost per complete delivery by 59.1\%. Relative to Sonnet, Haiku with AEA cost 88.9\% less overall and 88.8\% less per complete delivery. The models had different token prices and thinking settings (Supplementary Table~S5).

Sonnet passed 298/300 field and 297/300 complete checks. Haiku with AEA minus Sonnet gave 0.33 percentage points for fields ($-1.49$ to 3.40) and $-1.00$ for complete delivery ($-5.14$ to 2.63). We specified no equivalence or non-inferiority margin, so these results do not show that the two are equivalent.

\subsubsection{Explicit ERP plans}

\begin{figure}[!htbp]
\centering
\makebox[\textwidth][c]{\includegraphics[width=180mm]{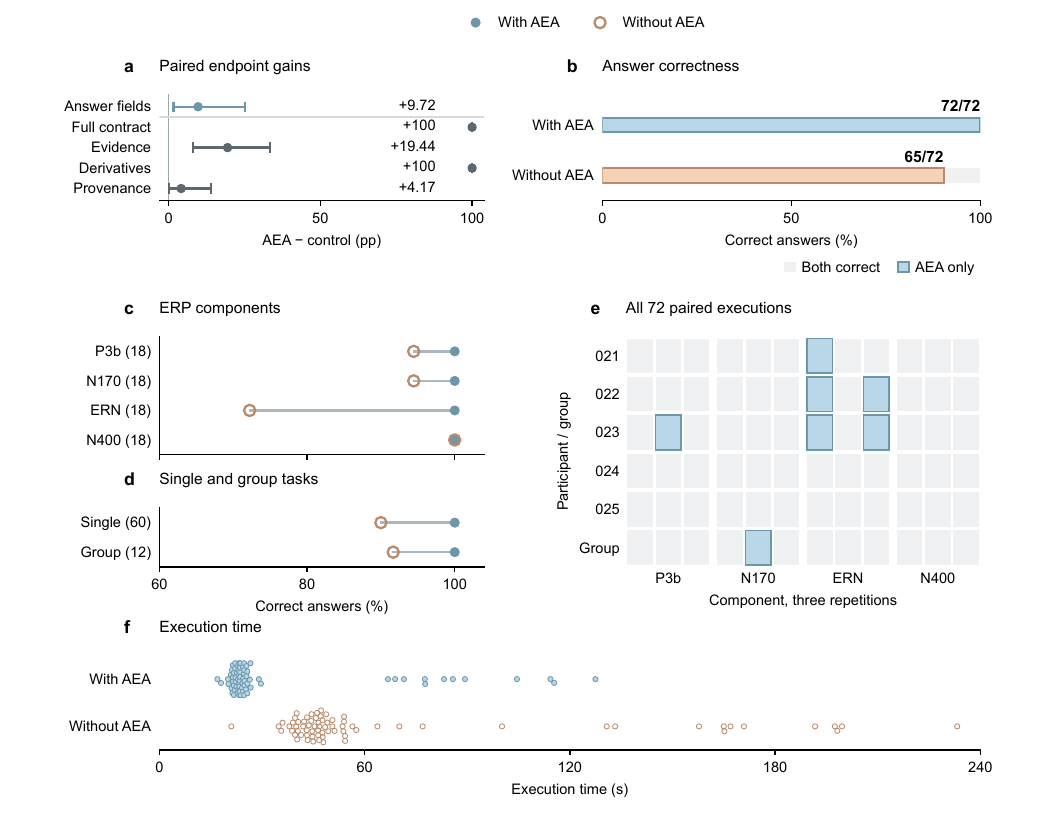}}
\caption{ERP execution under approved plans, with 24 requests, three repetitions and 72 sessions per arm. (a) Paired differences with approximate 95\,\% intervals allowing for variation across ERP components and participants. Answer correctness is the primary outcome. The $+100$ values reflect a file-format check that no control session passed, not better scientific answers. (b--d) Answer correctness overall, by component and by task type. Axes in (c,d) start at 60\,\%. Parentheses give sessions per arm. (e) All 72 pairs. Grey indicates both correct and blue only AEA correct. (f) All execution times. Single-participant answers require agreement within \SI{0.1}{\micro\volt}, and group answers require matching direction and significance. These requests informed resource development.}
\label{fig:erp-final}
\end{figure}

On 24 reused ERP CORE requests with three repetitions, Haiku answered 72/72 correctly with AEA and 65/72 without it (Fig.~\ref*{fig:erp-final}). The difference was 9.72 percentage points (approximate 95\% interval 1.62 to 25.31). Five of the seven control failures involved ERN. Without ERN the counts were 54/54 and 52/54. These requests had informed development of the resource, so they do not test new tasks.

All 72 AEA sessions used the dedicated ERP runner, retained the source DOI and passed derivative validation. No control passed this check, although 58/72 passed the evidence checks and 69/72 passed provenance checks. Both arms had to produce valid BIDS Derivatives, but neither could run the validator inside the execution environment. AEA supplied a tested writer. Most control failures were files that did not follow BIDS naming or pairing rules (Supplementary Table~S4). The 72/72 versus 0/72 complete-delivery result therefore depends on file structure and cannot measure the improvement in scientific answers.

AEA trailed the control in the first ERP and continuous-data rounds and was then revised. Supplementary Table~S4 lists all November comparisons.

\subsubsection{Multistep workflows}

We also tested longer workflows, in which the agent had to complete an entire N400, N2pc or memory-theta analysis. Complete delivery was the primary endpoint. Haiku passed 45/72 with AEA and 42/72 without. Field counts were 55/72 and 47/72. For N400 alone, the control completed more deliveries, 21/24 versus 18/24. Two pairs passed only with AEA and five only without it. Overall, 15 pairs passed only with AEA and 12 only without it, so AEA showed no clear advantage on these longer tasks (Supplementary Table~S4).

\begin{figure}[!htbp]
\centering
\includegraphics[width=\linewidth]{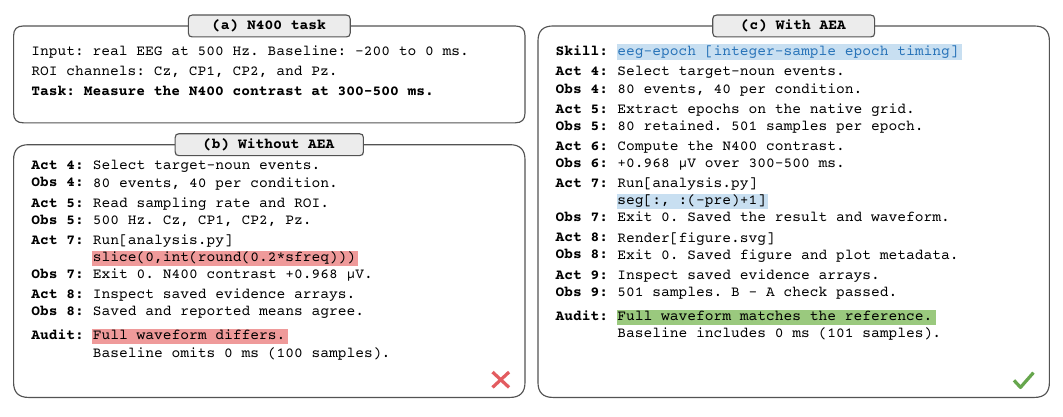}
\caption{One missing baseline sample in a selected N400 pair. (a) Task. (b,c) Steps without and with AEA, abbreviated. Act marks an agent action, Obs its result and Audit the final check. Both sessions kept 40 trials per condition and reported the same contrast, unexpected minus expected nouns at Cz/CP1/CP2/Pz over 300--500\,ms. At 500\,Hz the baseline from $-200$ to 0\,ms has 101 samples including zero, as in (c) and the reference, but only 100 in (b). Data are from NEMAR nm000228. The example illustrates a convention and does not represent the N400 result as a whole. Layout adapted from ReAct Fig.~1(2) \citep{Yao2023ReAct}.}
\label{fig:n400-execution-traces}
\end{figure}

The example below shows how one unstated convention can decide a delivery. Figure~\ref*{fig:n400-execution-traces} shows one of the two AEA-only passes. Both arms reported $+0.968$\,\uV{} to three decimals and passed the field check. Omitting the zero-time sample changed the saved curve enough to fail the evidence check. The plan specified an inclusive epoch and measurement window but gave the baseline as bounds without a separate endpoint instruction. We chose this pair after the evaluation to illustrate the discrepancy, so it does not represent the N400 result as a whole.
\setlength{\intextsep}{2pt}
\captionsetup{skip=5pt}

\subsection{Adapting analyses}
\label{sec:adapted-cases}

These examples test whether the same procedures carry over to other recordings and measures. They illustrate use and do not compare agents with and without AEA, except where stated.

\paragraph{Auditory oddball.}

\begin{figure}[!htbp]
\centering
\makebox[\textwidth][c]{\includegraphics[width=180mm]{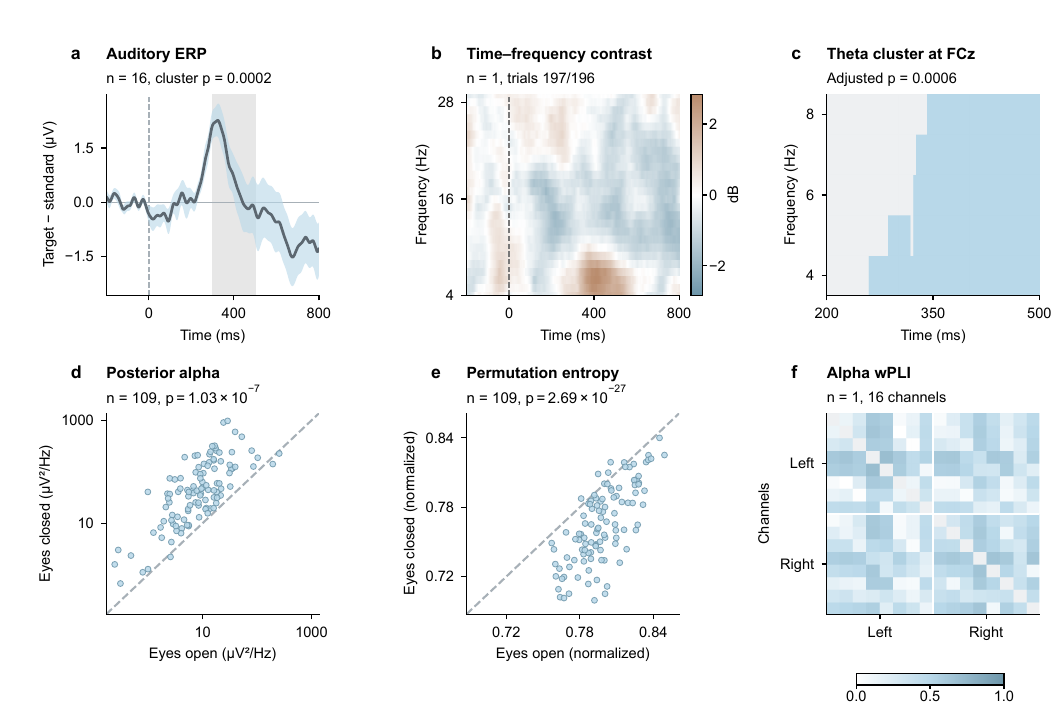}}
\caption{Adaptations to other recordings. (a) Target minus standard at Fz/Cz/Pz in 16 participants. Shading denotes $\pm1$ SEM. The grey band marks 300--500\,ms. The $p$ value tests a cluster. (b) Frontal incompatible minus compatible power in one Flankers participant (197 and 196 trials). (c) FCz slice of the joint 4--8\,Hz, 200--500\,ms cluster. Blue marks membership. The $p$ value accounts for three planned claims and does not locate a precise effect boundary \citep{Sassenhagen2019}. (d,e) Eyes-open and eyes-closed values in 109 participants after ICA and upsampling to 250\,Hz, compared with paired two-sided $t$ tests. Lines indicate equality, and points above them are higher with eyes closed. Panel d uses log axes for posterior 8--13\,Hz power density, but the test uses raw values. For panel e, results at the native 160\,Hz are in the text. (f) Ordinary temporal alpha weighted phase lag index (wPLI) for one 60\,s recording. Left channels are Fp1, F3, C3, P3, O1, F7, T3 and T5, followed by their right homologues. The diagonal is masked.}
\label{fig:adapted-cases}
\end{figure}

The auditory oddball case reused AEA's planning, preprocessing, ERP measurement, statistics and review procedures. The researcher approved the active-control blocks and the Fz, Cz and Pz electrodes for measuring the target-minus-standard ERP (Fig.~\ref*{fig:adapted-cases}a). Both runs, with and without AEA, processed 20 participants and retained 16 under the same trial-count criteria. Both yielded a mean difference of \SI{0.870}{\uV} over 300--500\,ms (descriptive 95\,\% $t$ interval, \(-0.353\) to \(2.093\)~\uV) and a positive cluster (\(p=0.0002\)). The interval describes the mean across the full measurement window, and the $p$ value refers to the cluster. Checks on saved epochs agreed with the delivered ERP and group statistics. Each condition was run once, so the comparison is descriptive.

\paragraph{Time and frequency.}

In one ERP CORE Flankers participant, incompatible minus compatible theta power at FCz/Fz/Cz was 1.367\,dB over 4--8\,Hz and 200--500\,ms (Fig.~\ref*{fig:adapted-cases}b,c). We retained 197 incompatible and 196 compatible trials. The blocked cluster test gave $p=0.0006$ after Bonferroni adjustment across three claims. The plotted array (\path{C3_inputs.npz}) uses extended epochs to avoid truncating wavelets. The earlier unextended calculation gave 1.279\,dB, a difference of 0.088\,dB.

\paragraph{Posterior alpha.}

Among 109 PhysioNet participants, posterior alpha power density was higher with eyes closed for 106 (Fig.~\ref*{fig:adapted-cases}d). The mean closed-minus-open difference was 81.05\,$\mu\mathrm{V}^{2}/\mathrm{Hz}$ ($p=1.03\times10^{-7}$). On a $\log_{10}$ scale, the mean difference was 0.704 ($t(108)=17.38$, $p=4.56\times10^{-33}$, Wilcoxon $p=1.64\times10^{-19}$), a geometric mean ratio of 5.06.

\paragraph{Sampling and complexity.}
At both sampling rates, eyes-open permutation entropy (PE) and Lempel--Ziv complexity (LZC) exceeded eyes-closed values on average after ICA (Fig.~\ref*{fig:adapted-cases}e shows PE at 250\,Hz). At the native 160\,Hz, closed minus open was $-0.03614$ for PE ($p=8.11\times10^{-26}$) and $-0.03381$ for LZC ($p=8.15\times10^{-9}$). Without ICA, the PE difference was $-0.03000$ ($p=1.93\times10^{-21}$). The LZC contrast without ICA did not reach significance at either 250\,Hz ($p=0.341$) or 160\,Hz ($p=0.759$).

For each eye state and each processing route, all 109 participants had higher PE and LZC at 160 than at 250\,Hz. The mean native-minus-upsampled increases ranged from 0.099 to 0.102 for PE and 0.131 to 0.138 for LZC. The directions and significance decisions for eye state persisted, but the contrast magnitudes changed (Supplementary Table~S3).

\paragraph{Connectivity.}
Figure~\ref*{fig:adapted-cases}f shows the ordinary Hilbert estimate for one 60\,s segment. The recipe calls for 120\,s and a multitaper estimate of debiased squared wPLI. These are descriptive comparisons of distinct estimators (Supplementary Table~S3, connectivity note).

\paragraph{Additional checks.}
Welch band power agreed with an independent NumPy implementation to floating-point precision after matching window periodicity and segment demeaning. On OpenNeuro ds000117, a six-run analysis with a 34.5\,ms trigger adjustment gave a face-minus-scrambled N170 of $-1.427$\,\uV{} ($t(15)=-12.21$, $p=3.4\times10^{-9}$), negative in all 16 participants.

Across these cases, the procedures reproduced expected effects, while settings such as ICA and sampling rate changed some values or decisions.

\FloatBarrier

\section{Discussion}

AEA helped a low-cost model return correct and complete EEG analyses when researchers had fixed the plan. The gain came mainly from applying the specified calculations consistently, and we saw no clear advantage on longer workflows.

Reusing a public EEG recording requires knowing what each event meant and what happened between a marker and a reported measurement. AEA links those decisions to scripts, source identifiers, checked derivatives and methods text. A reader can inspect the recorded decision, repeat the calculation or ask whether another implementation of the same plan agrees. The timing check shows why all three steps matter. Two pipelines can agree on a voltage even when the chosen window misses the negative peak.

Established packages and configurable workflows support reproducible analysis \citep{Gramfort2013,DelormeMakeig2004,Oostenveld2011,MNEBIDSPipeline}. BIDS Apps help reproduce execution environments and outputs \citep{Gorgolewski2017}. Here the reusable unit includes the EEG measurement, its input assumptions and a check against selected numerical outputs. Event labels still need interpretation. AEA does not automatically infer a study design from BIDS metadata or generate a complete Hierarchical Event Descriptor annotation.

Other systems generate notebooks, guide preprocessing, construct classifiers or coordinate clinical EEG tools \citep{Magland2025DANDI,Zhu2026EasyBCI,Wang2026NeuroWeaver,EEGAgent2025}. Our companion work CogEEGAgent \citep{CogEEGAgent2026} examines the agent's choice and verification of cognitive analyses, including inference after selection. Here researchers fix the scientific choices in advance. The objects of study are a reusable library, numerical agreement across implementations and the delivery of specified analyses. Our comparisons establish no ranking against other agent systems. Attention research illustrates distinct analysis goals within a shared paradigm, including preparatory oscillatory dynamics \citep{Hou2025Theta} and participant-specific decoding with feature attribution \citep{Zeng2026SubjectSpecific}.

The paired comparison measures the combined effect of procedures, executable helpers and their availability in the workspace. Most of the field difference arose on tasks for which the program passed objective checks. A fair test of skill organization itself would hold the information and helpers fixed. The recordings were additional samples from familiar sources, the task families informed development, and all same-model comparisons used one model in one execution framework. The multistep results caution against extrapolating to unfamiliar workflows. Neither researcher time nor autonomous method selection was measured.

The lower cost relative to Sonnet largely reflects model prices. Haiku with AEA consumed more input tokens than either alternative. Adding the library raised costs within Haiku. Sonnet also reviewed explanations or images, including its own model family's work. A different verdict format for that arm could affect the complete endpoint. The primary fields were checked without a model judge.

As in earlier studies of analysis variability \citep{Kabbara2023,Trubutschek2024EEGManyPipelines,Hou2026Preprocessing}, numerical choices can change estimates. Filter alignment improved agreement, but the initial upper transitions differed and EEGLAB was not further aligned. The engineering tolerance does not imply inferential equivalence. Implementations that share a kernel or input arrays provide limited independence. These checks do not extend to arbitrary generated scripts, between-group tests, $F$ tests or decisions about artefacts. The recorded cases illustrate individual workflows with human intervention.

For visual tasks, check the display delay and measurement window together before analysis. The original ERP comparisons, recorded N400, stimulus-locked Flankers analysis and visual stimulus-locked requests in the 144-session ERP CORE evaluation used unshifted markers. The separate multistep study also used the source timing. The ERP CORE display delay is specific to that acquisition setup. The change of sign at a fixed window and the post hoc nature of the shorter-window analysis limit physiological interpretation. Upsampling can increase similarity between adjacent samples, which is consistent with the lower complexity values at 250\,Hz \citep{BandtPompe2002,Aboy2006,Riedl2013}, and refitting ICA can change which components are removed. Complexity values are therefore not interchangeable across sampling rates, and users should retain the sampling rate, estimator and cleaning decisions with each derived measure.

AEA gives researchers a way to state an EEG analysis once, run it with an agent and check the result against saved evidence. Tests on new task families, other models and researcher time are the next steps.

\section{Methods}

\subsection{Using the resource}

\subsubsection{Installation}

AEA distributes Markdown instructions, Python templates, utilities and worked examples. Generated scripts use established EEG packages.

Installation creates the \texttt{aeais} Conda environment from \texttt{environment.yml}. The pinned file in \path{tools/env/} records a Linux x86\_64 build. An environment probe writes \texttt{ENVIRONMENT.json}. Agent use requires a separately authenticated Codex or Claude Code client with file and execution access.

Researchers supply recordings, event meanings and study choices. They approve the analysis plan and keep generated scripts and results in a separate study directory. The Python tutorial runs the fixed N400 example without a model. \path{docs/GETTING_STARTED.md} and \path{docs/EXAMPLES.md} describe installation and replay.

\subsubsection{Library architecture}

The library adapts the separation of execution, coordination and review in the research-agent framework ARIS \citep{Yang2026aris}. A registry records which outputs have been compared, under which settings and with which numerical engine.

\mne{} is the primary engine. Replacing a certified reference requires an explicit override. Automated checks compare saved numerical outputs and figures against reference records.

\subsubsection{Construction of skill content}

We drew procedures from textbooks, teaching materials, reporting guidance, methods papers and software examples. Language models suggested additional sources. We expressed the selected procedures as original instructions, templates and checks, including explicit Welch settings and trial-count rules.

Algorithm~\ref*{alg:spectral-skill} shows how an agent uses the spectral skill to test whether a notch filter reduced line noise. The plan fixes channels, frequency bands and estimators. The skill fixes details that a plan can leave to interpretation, such as trapezoidal integration with both band edges included. Blue shading marks steps supported by the skill.

\begin{algorithm}[!htbp]
\refstepcounter{algorithm}
\label{alg:spectral-skill}
\centering
\includegraphics[width=\linewidth]{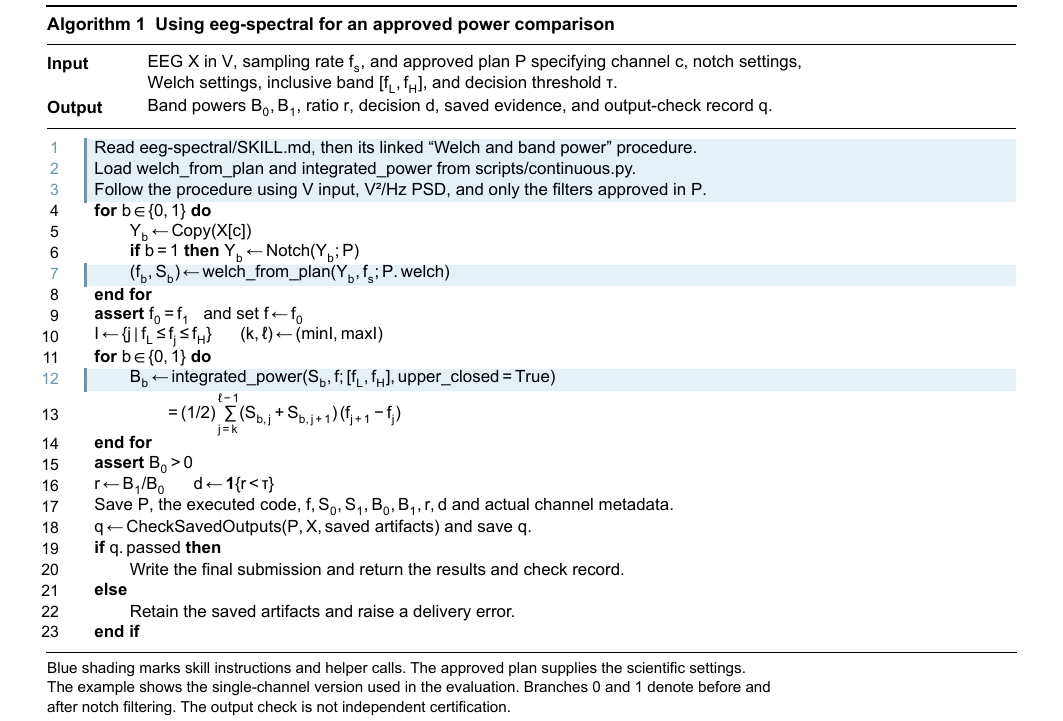}
\end{algorithm}

\subsection{Workflow examples}

\subsubsection{From data to outputs}
\label{sec:dataset-to-outputs}

\path{tools/auto_brief.py} extracts recording headers. A researcher adds event meanings and design information to \path{DATASET_BRIEF.md}. The approved \path{ANALYSIS_PLAN.md} links each question to a contrast, electrodes, windows or frequency bands, a test and an expected direction. An ambiguous pairing or group assignment requires clarification before choosing a test.

Stage directories retain preprocessing decisions, participant measurements, group inputs, figures, methods text and audit records. The environment and backend records identify the software used. The pipeline state points to saved outputs for resumption. For ERP derivatives, a separate validator checks the delivered dataset. These formal checks cannot tell whether the analyst chose appropriate events or a valid reference.

For example, a resting alpha plan fixes the channels and test. The recipe specifies an 8--13\,Hz band. The spectral skill records the segment length, taper and overlap with the frequencies, spectra and channel powers. These fields support methods reporting and permit recalculation.

Numerical checks compare saved arrays against references. Figure checks read back the plotted values, uncertainty bands and masks. A separate language model can flag concerns for researcher review. Verification has three levels. Saved session outcomes can be recounted without processing EEG or regrading. Existing deliveries can be checked against their original references. Reference results can be recomputed from provider EEG, approved plans and the recorded environment. None of these needs new agent sessions (see Code availability).

\subsubsection{Recorded N400 analysis}

For the recorded N400, the agent acknowledged the published value and excluded it from the analysis plan. The researcher approved the plan and accepted incomplete acquisition metadata. A zero-phase finite impulse response (FIR) filter with 33,793 taps at 1024\,Hz spans about 33\,s. Filtering continuous data before epoching avoids a separate boundary at every trial. Near a recording edge the estimate still depends on padding over approximately half the filter length. Supplementary Table~S6 gives the processing parameters and review decisions.

\subsubsection{Fixed N400 tutorial}

The v0.3.2 tutorial used sub-001 through sub-020. Codes 211/212 identified related and 221/222 unrelated targets. We filtered at 0.1--30\,Hz, resampled to 256\,Hz and referenced to the scalp average. Epochs ran from $-0.2$ to 0.8\,s with a baseline ending at zero. We required 30 trials per condition. The negative-tailed cluster test used CPz/Cz/Pz over 300--500\,ms, 5,000 permutations, seed 42 and a one-sided $t_{0.95}$ threshold in magnitude. We restricted full-montage adjacency to these electrodes and compared statistics replayed from participant averages with the original outputs.

\subsubsection{Auditory adaptation}

Separate internal runs processed raw N400 and auditory oddball data once per condition. Within each pair the model and task brief were fixed. The AEA arm also received the library at commit \texttt{150d0fb}. The brief supplied the scientific choices. These runs differ from the recorded N400 and the fixed tutorial.

The auditory case used OpenNeuro ds006480 v1.0.1 \citep{kim2025young}. With no native CPz channel, the researcher approved Fz/Cz/Pz (E6/E65/E34). We kept the approved blocks and trial minima even when four participants fell short. We checked group statistics and measurements from saved epochs. Supplementary Table~S6 distinguishes that check from raw replay.

\subsubsection{Time, frequency and connectivity}

The Flankers example reused saved ICA-cleaned continuous data. Morlet power used 4--29\,Hz, cycles equal to frequency/3, zero-mean wavelets, direct convolution and fourfold decimation. Input epochs extended to approximately \(-0.466\) to \(1.065\)\,s so the fixed \(-0.2\) to 0\,s baseline and reporting interval had complete sampled wavelet support. The time--frequency example used only 1.33 cycles at 4\,Hz and a 0.2\,s baseline, shorter than one 4\,Hz cycle. Extending epochs protects against edge truncation but cannot improve that low-frequency resolution. The original sample grid and all retained trials were preserved. Power was normalized separately within each trial as \(10\log_{10}(P/P_{\mathrm{baseline}})\). Cluster adjacency joined neighboring time and frequency bins with the three-channel triangulation. The positive-tailed maximum-cluster test used 5000 compatibility-label permutations within acquisition block and target-side strata, a 0.05 cluster-forming level and Bonferroni adjustment across the three existing claims. Inference is conditional on this participant's retained trials.

For Fig.~\ref*{fig:adapted-cases}f, we took the first 60\,s of Mumtaz H S10 eyes closed at 256\,Hz. We filtered 16 homologous channels with zero-phase FIR filters at 8--13 and 13--30\,Hz. Ordinary \texttt{wpli} divides the absolute temporal mean of the imaginary Hilbert cross-product by its mean absolute value. We averaged unique pairs within each hemisphere. On the same segment, we also computed multitaper \path{wpli2_debiased} on 30 non-overlapping 2\,s epochs. Pearson correlations use 120 unique edges per band. No extra cleaning or change of reference preceded that comparison.

\subsection{Agent evaluation}

\subsubsection{Models and roles}

Codex CLI 0.162.1 with \texttt{gpt-6.1-sol} at ultra effort generated the supervised N400 workflow using \mne{} 1.12.1 and AEA commit \texttt{721a01a}. Earlier result files were excluded from its workspace. Haiku 5.5 executed the paired studies. Sonnet 5.5 supplied the additional model comparison and reviewed required explanations and images on continuous requests. ERP and multistep grading was deterministic. Language models also assisted literature searches and editing. The author takes responsibility for the text.

\subsubsection{Continuous recordings}
\label{sec:paired-validation-methods}

We adapted the CodeAct loop and templates from the \href{https://github.com/xiaobaben/BrainBench}{BrainBench code repository} and its \href{https://huggingface.co/datasets/xbb083/BrainBench}{Foundational Analysis tasks}. The study uses a fixed subset of continuous-recording families and project-specific references, plans and grading. It does not reproduce an official benchmark score.

The 288-file snapshot includes working-tree changes to sample entropy and channel labels on top of \texttt{b52df1c}. We froze it along with requests, reference calculations and tolerances before the main sessions. Each participant contributed one recording and each recording five requests. We used the resting files for Subject19--Subject29 from EEG During Mental Arithmetic Tasks and healthy eyes-closed H S22--H S30 from Mumtaz 2016 \citep{Zyma2019EEGMAT,EEGMATDataset,Mumtaz2016Dataset}. The Mental Arithmetic recordings had already been notch filtered at 50\,Hz and cleaned with ICA by their provider. These records were absent from retained earlier runs. The sources and 19 task families had been used in development.

Both arms received identical task instructions and structured scientific plans. The intervention added selected procedures to model input and placed the frozen library, including executable helpers, in the workspace. The control had the same numerical packages and execution tools. We used \texttt{claude-haiku-5-5} with thinking disabled and medium effort. The CodeAct loop allowed 20 iterations, 2,048 non-final tokens, 1,024 final tokens, 8,000 observation characters and three recent tool-history pairs. A tool call could run for 150\,s and a session for 720\,s. The Apptainer image used Python 3.9, \mne{} 1.8.0, NumPy 1.26.4 and SciPy 1.13.1 with one processor, 4\,GiB and one thread per numerical library. Three paired repetitions per request used randomized order (seed 20261031). Agents could inspect their work before the first final submission. All assigned submissions counted regardless of helper use.

The primary endpoint compared \path{result.json} against author-written reference calculations independent of AEA helpers. Seventy requests tested numbers, rankings or categories, 20 tested status and paths and ten tested status alone. Correct reports of unavailable channels or intervals counted under the same rules in both arms. The complete endpoint also checked arrays, required files, consistency with the final report and any specified explanation or image. A model reviewed only the latter content after deterministic checks passed.

We averaged the three paired binary differences per request and weighted requests equally. For approximate 95\% intervals we drew independent exponential weights for each task family and each recording, multiplied them within request and normalized by their sum \citep{OwenEckles2012}. We used the 2.5th and 97.5th percentiles of 10,000 weighted means (seed 20261029, NumPy 2.4.3, linear interpolation). The frozen criterion required a positive mean and lower endpoint. These intervals cover variation across the represented family and recording factors conditional on the observed repetitions. They omit model updates, future execution variation and selection across rounds. Repetitions are not independent recordings.

Ordinary scalars and connectivity used relative and absolute tolerances of $10^{-4}$ and $10^{-6}$. PSD in $\mathrm{V}^2/\mathrm{Hz}$ used $10^{-4}$ and $10^{-18}$. Signals in volts used $10^{-5}$ and $2\times10^{-10}$. Time and frequency coordinates used absolute tolerance $10^{-6}$. European Data Format (EDF) output allowed two quantization steps plus $2\times10^{-10}$\,V.

\subsubsection{Model-free execution}

The single-command comparison used the same 100 structured contracts, input files, snapshot, container and objective checks. No model interpreted natural language. The runner could not see the answers. We skipped 21 requests without an applicable branch and counted them as unsupported. These requests asked for a processed EDF file (10), relative power around an individual alpha peak (5) or a ranking of Pearson correlations between electrode pairs (6). The snapshot has functions for these steps (\path{export_checked_edf}, \path{personalized_alpha_power} and \path{rank_distinct_pairs}), but the single command has no route that completes such requests. Five of the 79 attempted requests lacked the required matrix and heatmap. Five plotting requests (\texttt{case17}) initially failed because the font directory was absent. We repeated only those requests with the original read-only font mount and retained both records. No model charges accrued.

Each request contributed one program result and three sessions per model condition. We stratified by observed program coverage after execution and made no significance comparison between these repetition schemes. The post hoc exclusions in Supplementary Table~S5 omit the same requests in both arms and repeat the original interval calculation.

\subsubsection{Model and cost comparison}

We matched 300 additional \texttt{claude-sonnet-5-5} sessions without AEA to saved Haiku-with-AEA sessions by request and repetition. Sonnet used \texttt{between\_tools} thinking and medium effort. Both models used identical task limits, and neither was sent a temperature override. The reviewer used the same criteria with constrained verdicts for the Sonnet arm. We did not establish reviewer blinding.

Costs use recorded token counts and the prices retained at execution, including failed calls. We did not reconcile estimates with invoices. We excluded grading, estimated separately at US\$1.642 for the two Haiku arms together and US\$1.013 for Sonnet. Including grading, the Sonnet total was US\$14.327. The additional Sonnet sessions had a US\$20 ceiling (Supplementary Table~S5 reports actual usage).

\subsubsection{Explicit ERP plans}

Five individual requests per component (sub-021 through sub-025) and four group requests (sub-021 through sub-040) covered P3b, N170, ERN and N400. Plans fixed events, preprocessing, electrodes, windows and trial minima without ICA or rejection. All three rounds used these requests, with separate executions. The final resource included \path{tools/run_erp_plan.py}. Both arms had to save results under participant folders in an error-free BIDS derivative dataset. Validation took place outside the agent environment.

Individual answers had to match within 0.1\,\uV. Group answers had to match the direction and significance decisions of both the $t$ and cluster tests. Secondary checks covered evidence, derivatives, provenance and complete delivery. Intervals used the same crossed weighting and seed as above, with four components and six subject levels. Group requests shared a level and included the five individual participants. The few levels and their overlap limit precision. Because no request favoured the control on answers, strictly positive weights necessarily give a positive difference in every draw.

\subsubsection{Other rounds}

Supplementary Table~S4 includes an initial and a revised continuous round of 1,800 sessions each, both on the same 300 requests and 30 recordings. Both rounds used six recordings each from EEG During Mental Arithmetic Tasks, ISRUC-Sleep, Mumtaz 2016, BCI Competition 2020 Track 3 and SEED-V. Revisions between the rounds addressed output directories, status handling and matching continuous plans. Shared configurations were added to the notch PSD, line-noise ratio and alpha contrast tasks (families 17, 25 and 26). Scientific operations, references, scoring and tolerances were retained. We collected fresh deliveries in both arms and used the same crossed-weight calculation. The later 120 sessions used ten additional recordings. A separate 12-session engineering check of two known requests informed the final changes and is outside the comparative series.

The multistep evaluation fixed eight recordings per source and three matched repetitions per recording. It used noun trials from NEMAR \citep{NieuwlandNEMARDataset}, letter targets from the raw EEGManyLabs recordings \citep{ConstantEimerRawDataset} and working-memory trials from OpenNeuro \citep{PavlovVerbalWorkingMemoryDataset}. We alternated which condition ran first. The AEA arm received selected procedures and snapshot \texttt{ac4aa82}. Both arms had the same offline checks of fields, event audit, saved curves, requested figure and execution evidence. We retained prespecified insufficient-trial outcomes. The primary comparison describes complete deliveries on these recordings.

\subsection{Numerical validation}

We checked AEA against other toolboxes, separate implementations and inputs with known answers. Each check applies only to the stated output and configuration.

\subsubsection{Scope of agreement}

We defined numerical certification for a specified output and configuration. For mean amplitudes we compared AEA v0.3.2 with MNE-BIDS-Pipeline 1.10.1 \citep{MNEBIDSPipeline}. We used an engineering tolerance of 0.1\,\uV{} per comparison. Both pipelines share \mne{} kernels. We set no pass threshold for the original Octave comparisons. We show counts within the same tolerance for interpretation. The later matched MMN comparison required both the amplitude criterion and identical trial membership. For group statistics the archived program required identical cluster partitions and relative discrepancies no greater than $10^{-6}$. It divided each absolute difference by $\max(|t_{\mathrm{MNE}}|,10^{-300})$. The largest ratio across all five components was $4.35\times10^{-16}$, far below the $10^{-6}$ limit. These checks address implementation under the chosen specification.

\subsubsection{ERP processing}

ERP CORE provides 40 participants across six paradigms \citep{Kappenman2021,ERPCOREDataset}. For MMN we processed all 40 and compared the 38 retained by both AEA and the reference pipeline. For other components the reference run covered the first 20 by identifier. Fourteen had at least 15 error and 15 correct trials for ERN. We averaged the indicated electrodes and samples including both endpoints (Supplementary Table~S1). ERN was response-locked and other components stimulus-locked.

We omitted ICA and data-driven correction such as AutoReject \citep{Jas2017} to limit differences in trial selection. Only MMN used peak-to-peak rejection. This common configuration isolates selected implementation differences and differs from the cleaning used in the recorded cases.

We read the BIDS \texttt{.set} file, removed three electro-oculography channels and retained 30 scalp channels. The standard 10--20 montage supplied spatial adjacency. We used zero-phase Hamming-windowed \texttt{firwin} filters with automatic length and reflect-limited padding \citep{Widmann2015}. The lower transition was 0.1\,Hz and the upper transition one quarter of the low-pass frequency. We resampled to 256\,Hz by fast Fourier transform and applied the 30-channel average reference. This common reference held the spatial transformation fixed across components.

The original AEA and reference pipelines rounded \path{events.tsv} onsets to the resampled grid before epoching, baseline subtraction and condition averaging. The Octave implementations used matching event codes in the embedded event structures. \fieldtrip{} applied average reference before decimation. Original trial checks used counts by condition. Later checks compared individual trial identities for the reference pipeline and matched \fieldtrip{} MMN only.

\subsubsection{Visual stimulus timing}

The \href{https://github.com/lucklab/ERP_CORE}{ERP CORE scripts} correct a nominal 26\,ms liquid-crystal display delay with \texttt{Rounding} set to \texttt{earlier}. At 1024\,Hz this gives 26 samples. We added $26/1024$\,s to visual onsets used for N170, P3b and N400 before rounding to the 256\,Hz grid. We held all other settings fixed. We searched for the minimum of the group N170 difference wave over 80--250\,ms. The group minimum occurred at 152.34\,ms over the ROI and 148.44\,ms at PO8 using the original \path{events.tsv} times. Adding 26 samples (25.39\,ms) placed both minima at 125.00\,ms, within the published 110--150\,ms window for PO8 \citep{Kappenman2021}. This pattern is consistent with unadjusted markers, although peak timing alone cannot establish how the timestamps were recorded.

The published protocol uses the scalp average for N170 and the mean of P9/P10 as a mastoid proxy for P3b, N400, ERN and MMN \citep{Kappenman2021}. Reference choice affects the measured voltage. We repeated only P3b and N400 with P9/P10, retaining our windows and ROIs. This isolates reference sensitivity within the MNE processing route. It does not reproduce the full ERPLAB workflow.

The sensitivity analyses used unrounded participant contrasts, two-sided paired $t$ tests and 95\% $t$ intervals without multiplicity correction. Hedges' $g_z$ divides the mean paired difference by its sample standard deviation and applies the exact small-sample correction. Signed-rank checks used average ranks, omitted zero differences and used the two-sided normal approximation without continuity correction.

\subsubsection{Resting recordings}

We analysed the one-minute eyes-open and eyes-closed baselines from all 109 participants in the PhysioNet EEG Motor Movement/Imagery dataset \citep{Goldberger2000,Schalk2004,PhysioNetEEGDataset}. The released example used the first 20. The one-minute inputs fall short of the resting recipe recommendation of two minutes. The original route upsampled the 64 channels from 160 to 250\,Hz to meet a recipe minimum. We applied average reference and fitted 15 extended Infomax components (seed 42) on a 1\,Hz high-pass copy. We removed components labelled eye blink, muscle or heartbeat by ICLabel \citep{PionTonachini2019}. This rule omits the recipe's noise classes.

Posterior power used 1--45\,Hz filtering and Welch spectra over non-overlapping 2\,s Hamming windows. We averaged 8--13\,Hz bins over 15 occipital, parieto-occipital and parietal electrodes. We compared raw and log power within participants. For complexity we filtered at 0.5--45\,Hz, used the entire minute and averaged normalized channel scores. PE used order three and lag one sample. LZC used a binary sequence split at each channel's median. We repeated these measurements without upsampling, with ICA fitted separately at each rate and with ICA omitted at both rates.

\subsubsection{Face perception}

We compared the first run of OpenNeuro ds000117 \citep{WakemanHenson2015,OpenNeuroDS000117Dataset} with and without a 34.5\,ms trigger shift and a six-run analysis with that shift. The six-run analysis removed EEG061--064 before average reference. We used the four most posterior-lateral electrodes per hemisphere on the mean montage (EEG040, EEG048--053 and EEG060). The 130--200\,ms contrast required at least 30 faces and 15 scrambled trials, with 150\,\uV{} peak-to-peak rejection. The recipe requests 30 per condition. One participant retained 25 scrambled trials. In sub-02 run-04, two scrambled triggers rounded to one sample and only the first was retained. Cluster tests used all common channels in the window, a negative one-sided threshold, 5,000 permutations and seed 42.

\subsubsection{Independent implementations}

We ran \eeglab{} revision \texttt{4207693} and \fieldtrip{} (2017 release, build 20170830) under GNU Octave 10.3.0. The reference environment used \mne{} 1.12.1, NumPy 2.4.6 and SciPy 1.17.1. Each implementation loaded the same recordings with its own reader. With the Octave signal package unavailable, \eeglab{} used the cubic-spline fallback in \path{pop_resample}. \fieldtrip{} decimated by four after low-pass filtering.

We compared absolute and peak-to-peak rejection at 100\,\uV{} in \eeglab{}. The initial \fieldtrip{} filter was the \texttt{firws} heuristic with 0.2\,Hz transitions and the specified cutoff at $-6$\,dB. We did not run the general Butterworth default. For P3b we reduced the width to 0.1\,Hz and then interpreted the stated frequency as the passband edge. We applied the latter convention across components. Upper $-6$\,dB points still differed, at 33.75 or 45.0\,Hz in \mne{} versus 30.05 or 40.05\,Hz for the other two filters.

For the later MMN comparison we also matched the 0.1 and 7.5\,Hz transitions with native Hamming \texttt{firws} primitives. The 33,793 coefficients differed from \mne{} by at most $6.94\times10^{-17}$. Both arms used the same onsets rounded to nearest even on ties and equivalent odd-reflection padding. \fieldtrip{} retained its own decimation and trial rejection. It received neither reference amplitudes nor rejection masks. The remaining difference includes rounding of the archived reference to 0.001\,\uV. One standard trial crossed the rejection threshold under edge padding instead of odd reflection.

\subsubsection{Observed cluster statistics}

We exported the same participant difference waves and a 30-channel adjacency graph with 78 edges to both implementations. Each computed one-sample $t$ values against zero and connected supra-threshold samples in time and space \citep{MarisOostenveld2007}. \fieldtrip{} used \path{ft_timelockstatistics} with a dependent comparison against zero, maximum cluster sum and no minimum neighbour count. The compiled labeller was unavailable under Octave. We supplied an independent Octave function and compared partitions with \path{scipy.ndimage.label} on 12 seeded three-dimensional arrays.

An early full-epoch check used $t_{0.975}$ in \mne{} and $t_{0.95}$ in \fieldtrip{} for a one-sided 0.05 test. This error affected the diagnostic comparison. We used the correct $t_{0.95}$ magnitude in both programs for the matched windows, with sign set by contrast. MMN contributed 39 time samples from 38 participants. We compared observed maps point by point and partitions as sets of samples. Each test used 5,000 permutations, but the random draws differ across implementations. Cluster-level inference cannot establish the precise onset, offset or spatial extent of an effect \citep{Sassenhagen2019}.

\subsubsection{Spectral and figure checks}

We compared \mne{} with a separate NumPy Welch implementation using eyes-closed records S001--S012, 2\,s windows with 50\% overlap and bands 1--4, 4--8, 8--13 and 13--30\,Hz. We compared symmetric windows without segment demeaning against periodic windows with demeaning for Hamming and Hann tapers. Figure checks compared lines, uncertainty bands, units and masks with the intended arrays. Each check had to accept a correct figure and reject a deliberately corrupted version.

\subsubsection{Known inputs and quality control}

Nine further skills were checked on selected operations using analytic inputs or independently expressed reference calculations. These checks cover specified Morlet transforms, Fourier connectivity, ICA recovery, inverse estimates, decoding dispatch, permutation entropy, microstate transitions, a BrainVision round-trip and amplitude diagnostics. Their operation-specific settings and tolerances do not certify every route within a skill. Shared forward models and classifiers remain explicit in the source and decoding checks.

The revised quality-control helper separates exact constant segments, low-amplitude warnings and rapid changes. Constant segments require identical samples for at least 20\,ms. Low-amplitude warnings use complete approximately 100\,ms windows with peak-to-peak amplitude at most \SI{0.5}{\uV}. Rapid changes require adjacent differences of at least \SI{150}{\uV} for at least 5\,ms. Bad-channel candidates use a 5\,\% affected-duration criterion for constant or rapid-change segments. Low amplitude alone does not nominate a bad channel, and the helper leaves samples, annotations and bad-channel metadata unchanged. Retained controls include 27 clean analytic waveforms, injected faults and an injection check on the first 10\,s of three MNE sample EEG channels.

\section*{Statements and Declarations}

\subsection*{Ethics approval}

This study is a secondary analysis of existing de-identified recordings. We recruited no participants and collected no additional recordings. The author's institution does not require ethics review for such analyses. Ethics approval and consent for the original recordings are described in the source publications where reported.

\subsection*{Contributions}

D.H.\ designed the library and the certification protocol, implemented the analyses and wrote the manuscript.

\subsection*{Competing interests}

The author declares no competing interests.

\section*{Funding}

No funding was received for this study.

\section*{Data availability}

Saved session outcomes, selected group statistics and recount scripts are available from Zenodo (\url{https://doi.org/10.5281/zenodo.25829722}) \citep{Hou2026Recount}. The record contains no EEG signals or task text. Its only participant-level measurements are summary statistics for the single recording in Fig.~\ref*{fig:adapted-cases}f. Results are under CC BY 4.0 and scripts under the MIT licence, with source notices retained for statistics derived from ERP CORE. An earlier, larger record (\href{https://doi.org/10.5281/zenodo.24012489}{10.5281/zenodo.24012489}) remains restricted because it contained seven SEED-V signal segments that could not be redistributed. The corrected full archive has not yet been deposited.

Reused EEG data came from ERP CORE \citep{Kappenman2021,ERPCOREDataset}, PhysioNet EEG Motor Movement/Imagery \citep{Goldberger2000,Schalk2004,PhysioNetEEGDataset}, OpenNeuro ds000117 v1.0.6 \citep{WakemanHenson2015,OpenNeuroDS000117Dataset} and ds006480 v1.0.1 \citep{kim2025young}, the MNE sample dataset \citep{Gramfort2013,MNESampleDataset}, EEG During Mental Arithmetic Tasks v1.0.0 \citep{Zyma2019EEGMAT,EEGMATDataset}, Mumtaz 2016 v2 \citep{Mumtaz2016Dataset} and ISRUC-Sleep cohort I \citep{Khalighi2016ISRUC} (\url{https://sleeptight.isr.uc.pt/}). Dataset references provide their persistent identifiers.

BCI Competition 2020 Track 3 \citep{Jeong2022BCICompetition} was obtained from an \href{https://huggingface.co/datasets/raei/Jeong-2022-InternationalBCICompetition2020Review-track3}{unofficial mirror} of the provider's release (revision \texttt{7dcfba6}, CC BY 4.0). SEED-V \citep{Liu2022SEEDV} requires provider approval for academic use (\url{https://bcmi.sjtu.edu.cn/home/seed/seed-v.html}) and prohibits raw-data redistribution. Restricted SEED-V signals and private access links are excluded from the shared materials.

The multistep study used \href{https://doi.org/10.82901/nemar.nm000228.v1.1.0}{NEMAR nm000228 v1.1.0} \citep{NieuwlandNEMARDataset}, \href{https://doi.org/10.12751/g-node.crm6lj}{EEGManyLabs Eimer1996} \citep{ConstantEimerRawDataset} and \href{https://doi.org/10.18112/openneuro.ds003655.v1.0.0}{OpenNeuro ds003655 v1.0.0} \citep{PavlovVerbalWorkingMemoryDataset}. The source repositories govern access to the recordings. We retain participant summaries, comparison arrays, session outcomes and the two selected traces as separate derived records. Supplementary Data~1 is the 22-skill evidence table. Supplementary Tables~S1--S6 accompany the article.

\section*{Code availability}

AEA's code and skills are available under the MIT licence in the \href{https://github.com/dengzhe-hou/Auto-EEG-Analysis}{Auto-EEG-Analysis repository}. Recipes retain their declared licences. Installation and replay instructions are included.

The primary study used a 288-file working copy. Neither the base commit \texttt{b52df1c}, a package index release nor the current repository reconstructs it. The full archive, which has not yet been deposited, contains the tested snapshot, original plans, generated programs, first deliveries and verification records. Its version map and reproduction instructions distinguish summary replay, checking a delivery and recomputation with authorized inputs. Third-party code and task materials remain subject to their own licences.

The \repositorymethods{}, \skillevidence{}, \analysisdetails{} and \extendedrecords{} document earlier releases and historical comparisons. The recount scripts are in the Zenodo record listed under Data availability.

\bibliographystyle{naturemag}
\bibliography{references}

\begin{thebibliography}{10}
\expandafter\ifx\csname url\endcsname\relax
  \def\url#1{\texttt{#1}}\fi
\expandafter\ifx\csname urlprefix\endcsname\relax\def\urlprefix{URL }\fi
\providecommand{\bibinfo}[2]{#2}
\providecommand{\eprint}[2][]{\url{#2}}

\bibitem{Pernet2019}
\bibinfo{author}{Pernet, C.~R.} \emph{et~al.}
\newblock \bibinfo{title}{{EEG-BIDS}, an extension to the brain imaging data structure for electroencephalography}.
\newblock \emph{\bibinfo{journal}{Scientific Data}} \textbf{\bibinfo{volume}{6}}, \bibinfo{pages}{103} (\bibinfo{year}{2019}).
\newblock \urlprefix\url{http://dx.doi.org/10.1038/s41597-019-0104-8}.

\bibitem{Pernet2020}
\bibinfo{author}{Pernet, C.} \emph{et~al.}
\newblock \bibinfo{title}{Issues and recommendations from the {OHBM} {COBIDAS} {MEEG} committee for reproducible {EEG} and {MEG} research}.
\newblock \emph{\bibinfo{journal}{Nature Neuroscience}} \textbf{\bibinfo{volume}{23}}, \bibinfo{pages}{1473–1483} (\bibinfo{year}{2020}).
\newblock \urlprefix\url{http://dx.doi.org/10.1038/s41593-020-00709-0}.

\bibitem{Soskic2025}
\bibinfo{author}{{\v S}o{\v s}ki{\'c}, A.} \emph{et~al.}
\newblock \bibinfo{title}{{ARTEM-IS} for {ERP}: Agreed reporting template for {EEG} methodology---international standard for event-related potential experiments}.
\newblock \emph{\bibinfo{journal}{Psychophysiology}} \textbf{\bibinfo{volume}{62}}, \bibinfo{pages}{e70187} (\bibinfo{year}{2025}).
\newblock \urlprefix\url{http://dx.doi.org/10.1111/psyp.70187}.

\bibitem{Gramfort2013}
\bibinfo{author}{Gramfort, A.} \emph{et~al.}
\newblock \bibinfo{title}{{MEG} and {EEG} data analysis with {MNE-Python}}.
\newblock \emph{\bibinfo{journal}{Frontiers in Neuroscience}} \textbf{\bibinfo{volume}{7}}, \bibinfo{pages}{267} (\bibinfo{year}{2013}).
\newblock \urlprefix\url{http://dx.doi.org/10.3389/fnins.2013.00267}.

\bibitem{DelormeMakeig2004}
\bibinfo{author}{Delorme, A.} \& \bibinfo{author}{Makeig, S.}
\newblock \bibinfo{title}{{EEGLAB}: an open source toolbox for analysis of single-trial {EEG} dynamics including independent component analysis}.
\newblock \emph{\bibinfo{journal}{Journal of Neuroscience Methods}} \textbf{\bibinfo{volume}{134}}, \bibinfo{pages}{9–21} (\bibinfo{year}{2004}).
\newblock \urlprefix\url{http://dx.doi.org/10.1016/j.jneumeth.2003.10.009}.

\bibitem{Oostenveld2011}
\bibinfo{author}{Oostenveld, R.}, \bibinfo{author}{Fries, P.}, \bibinfo{author}{Maris, E.} \& \bibinfo{author}{Schoffelen, J.-M.}
\newblock \bibinfo{title}{{FieldTrip}: Open source software for advanced analysis of {MEG}, {EEG}, and invasive electrophysiological data}.
\newblock \emph{\bibinfo{journal}{Computational Intelligence and Neuroscience}} \textbf{\bibinfo{volume}{2011}}, \bibinfo{pages}{1–9} (\bibinfo{year}{2011}).
\newblock \urlprefix\url{http://dx.doi.org/10.1155/2011/156869}.

\bibitem{BigdelyShamlo2015}
\bibinfo{author}{Bigdely-Shamlo, N.}, \bibinfo{author}{Mullen, T.}, \bibinfo{author}{Kothe, C.}, \bibinfo{author}{Su, K.-M.} \& \bibinfo{author}{Robbins, K.~A.}
\newblock \bibinfo{title}{The {PREP} pipeline: standardized preprocessing for large-scale {EEG} analysis}.
\newblock \emph{\bibinfo{journal}{Frontiers in Neuroinformatics}} \textbf{\bibinfo{volume}{9}}, \bibinfo{pages}{16} (\bibinfo{year}{2015}).
\newblock \urlprefix\url{http://dx.doi.org/10.3389/fninf.2015.00016}.

\bibitem{GabardDurnam2018}
\bibinfo{author}{Gabard-Durnam, L.~J.}, \bibinfo{author}{Mendez~Leal, A.~S.}, \bibinfo{author}{Wilkinson, C.~L.} \& \bibinfo{author}{Levin, A.~R.}
\newblock \bibinfo{title}{The {Harvard} automated processing pipeline for electroencephalography ({HAPPE}): Standardized processing software for developmental and high-artifact data}.
\newblock \emph{\bibinfo{journal}{Frontiers in Neuroscience}} \textbf{\bibinfo{volume}{12}}, \bibinfo{pages}{97} (\bibinfo{year}{2018}).
\newblock \urlprefix\url{http://dx.doi.org/10.3389/fnins.2018.00097}.

\bibitem{Pedroni2019}
\bibinfo{author}{Pedroni, A.}, \bibinfo{author}{Bahreini, A.} \& \bibinfo{author}{Langer, N.}
\newblock \bibinfo{title}{{Automagic}: Standardized preprocessing of big {EEG} data}.
\newblock \emph{\bibinfo{journal}{NeuroImage}} \textbf{\bibinfo{volume}{200}}, \bibinfo{pages}{460–473} (\bibinfo{year}{2019}).
\newblock \urlprefix\url{http://dx.doi.org/10.1016/j.neuroimage.2019.06.046}.

\bibitem{GilAvila2023}
\bibinfo{author}{Gil~Ávila, C.} \emph{et~al.}
\newblock \bibinfo{title}{{DISCOVER-EEG}: an open, fully automated {EEG} pipeline for biomarker discovery in clinical neuroscience}.
\newblock \emph{\bibinfo{journal}{Scientific Data}} \textbf{\bibinfo{volume}{10}}, \bibinfo{pages}{613} (\bibinfo{year}{2023}).
\newblock \urlprefix\url{http://dx.doi.org/10.1038/s41597-023-02525-0}.

\bibitem{Zhang2025AgentSkills}
\bibinfo{author}{Zhang, B.}, \bibinfo{author}{Lazuka, K.} \& \bibinfo{author}{Murag, M.}
\newblock \bibinfo{title}{Equipping agents for the real world with {Agent Skills}}.
\newblock \bibinfo{howpublished}{Anthropic Engineering} (\bibinfo{year}{2025}).
\newblock \urlprefix\url{https://www.anthropic.com/engineering/equipping-agents-for-the-real-world-with-agent-skills}.
\newblock \bibinfo{note}{Accessed 5 October 2026}.

\bibitem{Kassis2026ScientificAgentSkills}
\bibinfo{author}{Kassis, T.}, \bibinfo{author}{Agarwal, V.}, \bibinfo{author}{He, Y.}, \bibinfo{author}{Patel, D.} \& \bibinfo{author}{Brueckner, A.~M.}
\newblock \bibinfo{title}{Scientific agent skills: A library of procedural knowledge for research agents}.
\newblock \bibinfo{howpublished}{arXiv:2609.00065v2} (\bibinfo{year}{2026}).
\newblock \urlprefix\url{https://arxiv.org/abs/2609.00065v2}.
\newblock \bibinfo{note}{Version 2, 2 September 2026}, \eprint{2609.00065}.

\bibitem{Ai2026SciVisAgentSkills}
\bibinfo{author}{Ai, K.}, \bibinfo{author}{Miao, H.}, \bibinfo{author}{Tang, K.}, \bibinfo{author}{Liu, S.} \& \bibinfo{author}{Wang, C.}
\newblock \bibinfo{title}{{SciVisAgentSkills}: Design and evaluation of agent skills for scientific data analysis and visualization}.
\newblock \bibinfo{howpublished}{arXiv:2606.05525v1} (\bibinfo{year}{2026}).
\newblock \urlprefix\url{https://arxiv.org/abs/2606.05525v1}.
\newblock \bibinfo{note}{Version 1, 4 June 2026}, \eprint{2606.05525}.

\bibitem{Li2026SkillsBench}
\bibinfo{author}{Li, X.} \emph{et~al.}
\newblock \bibinfo{title}{{SkillsBench}: Benchmarking how well agent skills work across diverse tasks}.
\newblock \bibinfo{howpublished}{arXiv:2602.12670v4 (preprint)} (\bibinfo{year}{2026}).
\newblock \eprint{2602.12670v4}.

\bibitem{Kappenman2021}
\bibinfo{author}{Kappenman, E.~S.}, \bibinfo{author}{Farrens, J.~L.}, \bibinfo{author}{Zhang, W.}, \bibinfo{author}{Stewart, A.~X.} \& \bibinfo{author}{Luck, S.~J.}
\newblock \bibinfo{title}{{ERP} {CORE}: An open resource for human event-related potential research}.
\newblock \emph{\bibinfo{journal}{NeuroImage}} \textbf{\bibinfo{volume}{225}}, \bibinfo{pages}{117465} (\bibinfo{year}{2021}).
\newblock \urlprefix\url{http://dx.doi.org/10.1016/j.neuroimage.2020.117465}.

\bibitem{ERPCOREDataset}
\bibinfo{author}{Luck, S.~J.}
\newblock \bibinfo{title}{{ERP CORE} (compendium of open resources and experiments)}.
\newblock \bibinfo{howpublished}{Open Science Framework, \url{https://doi.org/10.18115/D5JW4R}} (\bibinfo{year}{2020}).

\bibitem{Yao2023ReAct}
\bibinfo{author}{Yao, S.} \emph{et~al.}
\newblock \bibinfo{title}{{ReAct}: Synergizing reasoning and acting in language models}.
\newblock In \emph{\bibinfo{booktitle}{International Conference on Learning Representations}} (\bibinfo{year}{2023}).
\newblock \urlprefix\url{https://openreview.net/forum?id=WE_vluYUL-X}.

\bibitem{Sassenhagen2019}
\bibinfo{author}{Sassenhagen, J.} \& \bibinfo{author}{Draschkow, D.}
\newblock \bibinfo{title}{Cluster-based permutation tests of {MEG/EEG} data do not establish significance of effect latency or location}.
\newblock \emph{\bibinfo{journal}{Psychophysiology}} \textbf{\bibinfo{volume}{56}}, \bibinfo{pages}{e13335} (\bibinfo{year}{2019}).
\newblock \urlprefix\url{https://doi.org/10.1111/psyp.13335}.

\bibitem{MNEBIDSPipeline}
\bibinfo{author}{H{\"o}chenberger, R.} \emph{et~al.}
\newblock \bibinfo{title}{mne-tools/mne-bids-pipeline: v1.10.1}.
\newblock \bibinfo{howpublished}{Zenodo, \url{https://doi.org/10.5281/zenodo.19670260}; documentation \url{https://mne.tools/mne-bids-pipeline/}} (\bibinfo{year}{2026}).
\newblock \bibinfo{note}{Software release, version 1.10.1}.

\bibitem{Gorgolewski2017}
\bibinfo{author}{Gorgolewski, K.~J.} \emph{et~al.}
\newblock \bibinfo{title}{{BIDS} apps: Improving ease of use, accessibility, and reproducibility of neuroimaging data analysis methods}.
\newblock \emph{\bibinfo{journal}{PLOS Computational Biology}} \textbf{\bibinfo{volume}{13}}, \bibinfo{pages}{e1005209} (\bibinfo{year}{2017}).
\newblock \urlprefix\url{http://dx.doi.org/10.1371/journal.pcbi.1005209}.

\bibitem{Magland2025DANDI}
\bibinfo{author}{Magland, J.~F.}, \bibinfo{author}{Ly, R.}, \bibinfo{author}{R{\"u}bel, O.} \& \bibinfo{author}{Dichter, B.}
\newblock \bibinfo{title}{Facilitating analysis of open neurophysiology data on the {DANDI} archive using large language model tools}.
\newblock \emph{\bibinfo{journal}{Scientific Data}} \textbf{\bibinfo{volume}{12}}, \bibinfo{pages}{1988} (\bibinfo{year}{2025}).
\newblock \urlprefix\url{http://dx.doi.org/10.1038/s41597-025-06285-x}.

\bibitem{Zhu2026EasyBCI}
\bibinfo{author}{Zhu, Y.} \emph{et~al.}
\newblock \bibinfo{title}{{EasyBCI} agent: Towards universal neural data preprocessing for brain-computer interfaces}.
\newblock \bibinfo{howpublished}{arXiv:2607.29007v3 (preprint)} (\bibinfo{year}{2026}).
\newblock \eprint{2607.29007v3}.

\bibitem{Wang2026NeuroWeaver}
\bibinfo{author}{Wang, G.}, \bibinfo{author}{Yang, S.} \& \bibinfo{author}{Liu, F.}
\newblock \bibinfo{title}{{NeuroWeaver}: An autonomous evolutionary agent for exploring the programmatic space of {EEG} analysis pipelines}.
\newblock \bibinfo{howpublished}{arXiv:2602.13473v4 (preprint)} (\bibinfo{year}{2026}).
\newblock \eprint{2602.13473v4}.

\bibitem{EEGAgent2025}
\bibinfo{author}{Zhao, S.}, \bibinfo{author}{Peng, M.}, \bibinfo{author}{Jiang, H.}, \bibinfo{author}{Li, T.} \& \bibinfo{author}{Li, S.}
\newblock \bibinfo{title}{{EEG Agent}: A unified framework for automated {EEG} analysis using large language models}.
\newblock \emph{\bibinfo{journal}{Proceedings of the AAAI Conference on Artificial Intelligence}} \textbf{\bibinfo{volume}{40}}, \bibinfo{pages}{18063--18071} (\bibinfo{year}{2026}).
\newblock \urlprefix\url{https://doi.org/10.1609/aaai.v40i21.38867}.

\bibitem{CogEEGAgent2026}
\bibinfo{author}{Hou, D.}, \bibinfo{author}{Jiang, L.}, \bibinfo{author}{Lin, F.} \& \bibinfo{author}{Yamada, K.~D.}
\newblock \bibinfo{title}{{CogEEGAgent}: Toward autonomous cognitive {EEG} analysis with grounded execution and selection-aware verification}.
\newblock \bibinfo{howpublished}{arXiv:2607.25045 (preprint)} (\bibinfo{year}{2026}).
\newblock \eprint{2607.25045}.

\bibitem{Hou2025Theta}
\bibinfo{author}{Hou, D.}, \bibinfo{author}{Sun, S.}, \bibinfo{author}{Hatori, Y.}, \bibinfo{author}{Tseng, C.-h.} \& \bibinfo{author}{Shioiri, S.}
\newblock \bibinfo{title}{Task-constrained self-initiated attention shifts are indexed by frontal-midline theta ramping}.
\newblock \emph{\bibinfo{journal}{Frontiers in Human Neuroscience}} \textbf{\bibinfo{volume}{19}}, \bibinfo{pages}{1708257} (\bibinfo{year}{2025}).
\newblock \urlprefix\url{https://doi.org/10.3389/fnhum.2025.1708257}.

\bibitem{Zeng2026SubjectSpecific}
\bibinfo{author}{Zeng, Y.} \emph{et~al.}
\newblock \bibinfo{title}{Subject-specific analysis of self-initiated attention shifts from {EEG} with controlled internal and external attention conditions}.
\newblock \bibinfo{howpublished}{Preprint at \url{https://arxiv.org/abs/2605.18251v2}} (\bibinfo{year}{2026}).
\newblock \bibinfo{note}{Accepted at IEEE SMC 2026}.

\bibitem{Kabbara2023}
\bibinfo{author}{Kabbara, A.}, \bibinfo{author}{Forde, N.}, \bibinfo{author}{Maumet, C.} \& \bibinfo{author}{Hassan, M.}
\newblock \bibinfo{title}{Successful reproduction of a large {EEG} study across software packages}.
\newblock \emph{\bibinfo{journal}{Neuroimage: Reports}} \textbf{\bibinfo{volume}{3}}, \bibinfo{pages}{100169} (\bibinfo{year}{2023}).
\newblock \urlprefix\url{http://dx.doi.org/10.1016/j.ynirp.2023.100169}.

\bibitem{Trubutschek2024EEGManyPipelines}
\bibinfo{author}{Tr{\"u}butschek, D.} \emph{et~al.}
\newblock \bibinfo{title}{{EEGManyPipelines}: A large-scale, grassroots multi-analyst study of electroencephalography analysis practices in the wild}.
\newblock \emph{\bibinfo{journal}{Journal of Cognitive Neuroscience}} \textbf{\bibinfo{volume}{36}}, \bibinfo{pages}{217--224} (\bibinfo{year}{2024}).
\newblock \urlprefix\url{https://doi.org/10.1162/jocn_a_02087}.

\bibitem{Hou2026Preprocessing}
\bibinfo{author}{Hou, D.} \emph{et~al.}
\newblock \bibinfo{title}{Same brain, different prediction: How preprocessing choices undermine {EEG} decoding reliability}.
\newblock \bibinfo{howpublished}{Preprint at \url{https://arxiv.org/abs/2605.07212}} (\bibinfo{year}{2026}).

\bibitem{BandtPompe2002}
\bibinfo{author}{Bandt, C.} \& \bibinfo{author}{Pompe, B.}
\newblock \bibinfo{title}{Permutation entropy: A natural complexity measure for time series}.
\newblock \emph{\bibinfo{journal}{Physical Review Letters}} \textbf{\bibinfo{volume}{88}}, \bibinfo{pages}{174102} (\bibinfo{year}{2002}).
\newblock \urlprefix\url{https://doi.org/10.1103/PhysRevLett.88.174102}.

\bibitem{Aboy2006}
\bibinfo{author}{Aboy, M.}, \bibinfo{author}{Hornero, R.}, \bibinfo{author}{Ab{\'a}solo, D.} \& \bibinfo{author}{Alvarez, D.}
\newblock \bibinfo{title}{Interpretation of the {Lempel-Ziv} complexity measure in the context of biomedical signal analysis}.
\newblock \emph{\bibinfo{journal}{IEEE Transactions on Biomedical Engineering}} \textbf{\bibinfo{volume}{53}}, \bibinfo{pages}{2282--2288} (\bibinfo{year}{2006}).
\newblock \urlprefix\url{https://doi.org/10.1109/TBME.2006.883696}.

\bibitem{Riedl2013}
\bibinfo{author}{Riedl, M.}, \bibinfo{author}{M{\"u}ller, A.} \& \bibinfo{author}{Wessel, N.}
\newblock \bibinfo{title}{Practical considerations of permutation entropy: A tutorial review}.
\newblock \emph{\bibinfo{journal}{The European Physical Journal Special Topics}} \textbf{\bibinfo{volume}{222}}, \bibinfo{pages}{249--262} (\bibinfo{year}{2013}).
\newblock \urlprefix\url{https://doi.org/10.1140/epjst/e2013-01862-7}.

\bibitem{Yang2026aris}
\bibinfo{author}{Yang, R.}, \bibinfo{author}{Li, Y.} \& \bibinfo{author}{Li, S.}
\newblock \bibinfo{title}{{ARIS}: Autonomous research via adversarial multi-agent collaboration}.
\newblock \bibinfo{howpublished}{arXiv:2605.03042} (\bibinfo{year}{2026}).
\newblock \eprint{2605.03042}.

\bibitem{kim2025young}
\bibinfo{author}{Kim, A.~J.}, \bibinfo{author}{Mather, M.}, \bibinfo{author}{Morales, S.} \& \bibinfo{author}{Senior, J.}
\newblock \bibinfo{title}{Young adult resting state and auditory oddball task {EEG} data}.
\newblock \bibinfo{howpublished}{OpenNeuro, \url{https://doi.org/10.18112/openneuro.ds006480.v1.0.1}} (\bibinfo{year}{2025}).
\newblock \bibinfo{note}{Version 1.0.1}.

\bibitem{Zyma2019EEGMAT}
\bibinfo{author}{Zyma, I.} \emph{et~al.}
\newblock \bibinfo{title}{Electroencephalograms during mental arithmetic task performance}.
\newblock \emph{\bibinfo{journal}{Data}} \textbf{\bibinfo{volume}{4}}, \bibinfo{pages}{14} (\bibinfo{year}{2019}).
\newblock \urlprefix\url{https://doi.org/10.3390/data4010014}.

\bibitem{EEGMATDataset}
\bibinfo{author}{Zyma, I.}, \bibinfo{author}{Seleznov, I.}, \bibinfo{author}{Popov, A.}, \bibinfo{author}{Chernykh, M.} \& \bibinfo{author}{Shpenkov, O.}
\newblock \bibinfo{title}{{EEG} during mental arithmetic tasks, version 1.0.0}.
\newblock \bibinfo{howpublished}{PhysioNet} (\bibinfo{year}{2018}).
\newblock \urlprefix\url{https://physionet.org/content/eegmat/1.0.0/}.

\bibitem{Mumtaz2016Dataset}
\bibinfo{author}{Mumtaz, W.}
\newblock \bibinfo{title}{{MDD} patients and healthy controls {EEG} data (new), version 2}.
\newblock \bibinfo{howpublished}{figshare} (\bibinfo{year}{2016}).
\newblock \urlprefix\url{https://doi.org/10.6084/m9.figshare.4244171.v2}.

\bibitem{OwenEckles2012}
\bibinfo{author}{Owen, A.~B.} \& \bibinfo{author}{Eckles, D.}
\newblock \bibinfo{title}{Bootstrapping data arrays of arbitrary order}.
\newblock \emph{\bibinfo{journal}{The Annals of Applied Statistics}} \textbf{\bibinfo{volume}{6}}, \bibinfo{pages}{895--927} (\bibinfo{year}{2012}).
\newblock \urlprefix\url{https://doi.org/10.1214/12-AOAS547}.

\bibitem{NieuwlandNEMARDataset}
\bibinfo{author}{Nieuwland, M.~S.} \emph{et~al.}
\newblock \bibinfo{title}{{Nieuwland et al. 2018: Multi-site N400 Replication Study}}.
\newblock \bibinfo{howpublished}{NEMAR, version 1.1.0} (\bibinfo{year}{2026}).
\newblock \urlprefix\url{https://doi.org/10.82901/nemar.nm000228.v1.1.0}.

\bibitem{ConstantEimerRawDataset}
\bibinfo{author}{Constant, M.} \emph{et~al.}
\newblock \bibinfo{title}{{EEGManyLabs - Replication Raw Dataset - Eimer1996}}.
\newblock \bibinfo{howpublished}{G-Node} (\bibinfo{year}{2025}).
\newblock \urlprefix\url{https://doi.org/10.12751/g-node.crm6lj}.

\bibitem{PavlovVerbalWorkingMemoryDataset}
\bibinfo{author}{Pavlov, Y.~G.}
\newblock \bibinfo{title}{{VerbalWorkingMemory}}.
\newblock \bibinfo{howpublished}{OpenNeuro, version 1.0.0} (\bibinfo{year}{2021}).
\newblock \urlprefix\url{https://doi.org/10.18112/openneuro.ds003655.v1.0.0}.

\bibitem{Jas2017}
\bibinfo{author}{Jas, M.}, \bibinfo{author}{Engemann, D.~A.}, \bibinfo{author}{Bekhti, Y.}, \bibinfo{author}{Raimondo, F.} \& \bibinfo{author}{Gramfort, A.}
\newblock \bibinfo{title}{{Autoreject}: Automated artifact rejection for {MEG} and {EEG} data}.
\newblock \emph{\bibinfo{journal}{NeuroImage}} \textbf{\bibinfo{volume}{159}}, \bibinfo{pages}{417–429} (\bibinfo{year}{2017}).
\newblock \urlprefix\url{http://dx.doi.org/10.1016/j.neuroimage.2017.06.030}.

\bibitem{Widmann2015}
\bibinfo{author}{Widmann, A.}, \bibinfo{author}{Schröger, E.} \& \bibinfo{author}{Maess, B.}
\newblock \bibinfo{title}{Digital filter design for electrophysiological data – a practical approach}.
\newblock \emph{\bibinfo{journal}{Journal of Neuroscience Methods}} \textbf{\bibinfo{volume}{250}}, \bibinfo{pages}{34–46} (\bibinfo{year}{2015}).
\newblock \urlprefix\url{http://dx.doi.org/10.1016/j.jneumeth.2014.08.002}.

\bibitem{Goldberger2000}
\bibinfo{author}{Goldberger, A.~L.} \emph{et~al.}
\newblock \bibinfo{title}{{PhysioBank}, {PhysioToolkit}, and {PhysioNet}: Components of a new research resource for complex physiologic signals}.
\newblock \emph{\bibinfo{journal}{Circulation}} \textbf{\bibinfo{volume}{101}}, \bibinfo{pages}{e215--e220} (\bibinfo{year}{2000}).
\newblock \urlprefix\url{http://dx.doi.org/10.1161/01.CIR.101.23.e215}.

\bibitem{Schalk2004}
\bibinfo{author}{Schalk, G.}, \bibinfo{author}{McFarland, D.}, \bibinfo{author}{Hinterberger, T.}, \bibinfo{author}{Birbaumer, N.} \& \bibinfo{author}{Wolpaw, J.}
\newblock \bibinfo{title}{{BCI2000}: A general-purpose brain-computer interface ({BCI}) system}.
\newblock \emph{\bibinfo{journal}{IEEE Transactions on Biomedical Engineering}} \textbf{\bibinfo{volume}{51}}, \bibinfo{pages}{1034–1043} (\bibinfo{year}{2004}).
\newblock \urlprefix\url{http://dx.doi.org/10.1109/TBME.2004.827072}.

\bibitem{PhysioNetEEGDataset}
\bibinfo{author}{Schalk, G.}
\newblock \bibinfo{title}{{EEG} motor movement/imagery dataset}.
\newblock \bibinfo{howpublished}{PhysioNet, \url{https://doi.org/10.13026/C28G6P}} (\bibinfo{year}{2009}).
\newblock \bibinfo{note}{Version 1.0.0}.

\bibitem{PionTonachini2019}
\bibinfo{author}{Pion-Tonachini, L.}, \bibinfo{author}{Kreutz-Delgado, K.} \& \bibinfo{author}{Makeig, S.}
\newblock \bibinfo{title}{{ICLabel}: An automated electroencephalographic independent component classifier, dataset, and website}.
\newblock \emph{\bibinfo{journal}{NeuroImage}} \textbf{\bibinfo{volume}{198}}, \bibinfo{pages}{181--197} (\bibinfo{year}{2019}).
\newblock \urlprefix\url{https://doi.org/10.1016/j.neuroimage.2019.05.026}.

\bibitem{WakemanHenson2015}
\bibinfo{author}{Wakeman, D.~G.} \& \bibinfo{author}{Henson, R.~N.}
\newblock \bibinfo{title}{A multi-subject, multi-modal human neuroimaging dataset}.
\newblock \emph{\bibinfo{journal}{Scientific Data}} \textbf{\bibinfo{volume}{2}}, \bibinfo{pages}{150001} (\bibinfo{year}{2015}).
\newblock \urlprefix\url{http://dx.doi.org/10.1038/sdata.2015.1}.

\bibitem{OpenNeuroDS000117Dataset}
\bibinfo{author}{Wakeman, D.~G.} \& \bibinfo{author}{Henson, R.~N.}
\newblock \bibinfo{title}{Multisubject, multimodal face processing}.
\newblock \bibinfo{howpublished}{OpenNeuro, \url{https://doi.org/10.18112/openneuro.ds000117.v1.0.6}} (\bibinfo{year}{2024}).
\newblock \bibinfo{note}{Version 1.0.6}.

\bibitem{MarisOostenveld2007}
\bibinfo{author}{Maris, E.} \& \bibinfo{author}{Oostenveld, R.}
\newblock \bibinfo{title}{Nonparametric statistical testing of {EEG}- and {MEG-data}}.
\newblock \emph{\bibinfo{journal}{Journal of Neuroscience Methods}} \textbf{\bibinfo{volume}{164}}, \bibinfo{pages}{177–190} (\bibinfo{year}{2007}).
\newblock \urlprefix\url{http://dx.doi.org/10.1016/j.jneumeth.2007.03.024}.

\bibitem{Hou2026Recount}
\bibinfo{author}{Hou, D.}
\newblock \bibinfo{title}{{Session outcomes and recount scripts for ``Reusable skills for EEG analysis with AI agents''}}.
\newblock \bibinfo{howpublished}{Zenodo, version 1.0.0} (\bibinfo{year}{2026}).
\newblock \urlprefix\url{https://doi.org/10.5281/zenodo.25829722}.

\bibitem{MNESampleDataset}
\bibinfo{author}{Gramfort, A.} \emph{et~al.}
\newblock \bibinfo{title}{{MNE}}.
\newblock \bibinfo{howpublished}{Open Science Framework, \url{https://osf.io/rxvq7/}} (\bibinfo{year}{2026}).
\newblock \bibinfo{note}{Sample dataset distribution; OSF project last updated 21 July 2026}.

\bibitem{Khalighi2016ISRUC}
\bibinfo{author}{Khalighi, S.}, \bibinfo{author}{Sousa, T.}, \bibinfo{author}{Santos, J.~M.} \& \bibinfo{author}{Nunes, U.}
\newblock \bibinfo{title}{{ISRUC-Sleep}: A comprehensive public dataset for sleep researchers}.
\newblock \emph{\bibinfo{journal}{Computer Methods and Programs in Biomedicine}} \textbf{\bibinfo{volume}{124}}, \bibinfo{pages}{180--192} (\bibinfo{year}{2016}).
\newblock \urlprefix\url{https://doi.org/10.1016/j.cmpb.2015.10.013}.

\bibitem{Jeong2022BCICompetition}
\bibinfo{author}{Jeong, J.-H.} \emph{et~al.}
\newblock \bibinfo{title}{{2020 International} brain--computer interface competition: A review}.
\newblock \emph{\bibinfo{journal}{Frontiers in Human Neuroscience}} \textbf{\bibinfo{volume}{16}}, \bibinfo{pages}{898300} (\bibinfo{year}{2022}).
\newblock \urlprefix\url{https://doi.org/10.3389/fnhum.2022.898300}.

\bibitem{Liu2022SEEDV}
\bibinfo{author}{Liu, W.}, \bibinfo{author}{Qiu, J.-L.}, \bibinfo{author}{Zheng, W.-L.} \& \bibinfo{author}{Lu, B.-L.}
\newblock \bibinfo{title}{Comparing recognition performance and robustness of multimodal deep learning models for multimodal emotion recognition}.
\newblock \emph{\bibinfo{journal}{IEEE Transactions on Cognitive and Developmental Systems}} \textbf{\bibinfo{volume}{14}}, \bibinfo{pages}{715--729} (\bibinfo{year}{2022}).
\newblock \urlprefix\url{https://doi.org/10.1109/TCDS.2021.3071170}.

\end{thebibliography}

\ifdefined\AEAArticleOnly
\else
\clearpage
\nolinenumbers


\section*{Supplementary material}

# Supplementary Information

## Reusable skills for EEG analysis with AI agents


Dengzhe Hou


**Supplementary Table S1:** ERP settings and agreement. Times in ms include both endpoints. Trial minima follow contrast order.

| ERP | Contrast | Window | Epoch | Baseline | Trials | Electrodes | $n$/P/E | FieldTrip (µV) |
|---|---|---|---|---|---|---|---|---|
| MMN | Deviant − standard | 100–250 | −200 to 500 | −200 to 0 | 50 and 150 | Fz/FCz/Cz | 38/38/33 | 0.1888→0.1838 |
| P3b | Rare − frequent | 300–500 | −200 to 800 | −200 to 0 | 30 and 100 | Fz/Cz/Pz/CPz | 20/20/20 | 0.7214→0.0496 |
| N170 | Faces − cars | 130–200 | −200 to 500 | −200 to 0 | 30 each | PO7/PO8/P7/P8 | 20/20/16 | 0.1170→0.0993 |
| ERN | Error − correct | 0–100 | −400 to 600 | −400 to −200 | 15 each | FCz/Fz/Cz | 14/14/12 | 0.3658→0.0697 |
| N400 | Unrelated − related | 300–500 | −200 to 800 | −200 to 0 | 30 each | CPz/Cz/Pz | 20/20/20 | 0.2287→0.0500 |

$n$/P/E gives shared participants and counts within 0.1 µV of AEA for MNE-BIDS-Pipeline (shared kernels) and EEGLAB (descriptive). FieldTrip shows maximum absolute differences before and after filter alignment. Further MMN matching gave 0.000495 µV and identical retained trials. Pipeline maxima in row order were 0.090, 0.000, 0.011, 0.032 and 0.006 µV. We used a 30-channel average, 256 Hz and 0.1–30 Hz (N170, 0.1–40 Hz). Only MMN used 100 µV peak-to-peak rejection. ERN was response-locked. Other components used the original stimulus codes. MMN inclusion differed across programs. EEGLAB agreement was 20/20 for P3b, 16/20 for N170, 12/14 for ERN, 20/20 for N400 and 33/38 for MMN. For MMN, EEGLAB retained 39 participants. Maximum absolute differences were 0.2330 µV with peak-to-peak rejection and 0.2365 µV with an absolute-voltage cutoff.

**Supplementary Table S2:** Timing sensitivity in 20 ERP CORE participants. A shift of 26 samples equals 25.39 ms.

| Site or reference | Shift | Mean [95% interval] (µV) | $t(19)$ | $p$ | $g_z$ | Sign $n$ |
|---|---|---|---|---|---|---|
| **N170, faces minus cars, original 130–200 ms, scalp average** | | | | | | |
| ROI | 0 | −1.181 [−1.737, −0.626] | −4.451 | $2.74 \times 10^{-4}$ | −0.955 | 16 |
| ROI | +26 | +0.320 [−0.513, 1.153] | 0.804 | 0.431 | 0.173 | 10 |
| PO8 | 0 | −0.896 [−1.673, −0.119] | −2.413 | 0.0261 | −0.518 | 13 |
| PO8 | +26 | +1.065 [0.063, 2.067] | 2.224 | 0.0385 | 0.477 | 6 |
| **N170, faces minus cars, post hoc 110–150 ms, scalp average** | | | | | | |
| ROI | 0 | −1.249 [−1.791, −0.706] | −4.817 | $1.20 \times 10^{-4}$ | −1.034 | 17 |
| ROI | +26 | −2.774 [−3.539, −2.009] | −7.591 | $3.62 \times 10^{-7}$ | −1.629 | 19 |
| PO8 | 0 | −1.868 [−2.714, −1.021] | −4.619 | $1.87 \times 10^{-4}$ | −0.991 | 16 |
| PO8 | +26 | −2.894 [−4.046, −1.743] | −5.261 | $4.46 \times 10^{-5}$ | −1.129 | 18 |
| **P3b, rare minus frequent, 300–500 ms** | | | | | | |
| Average | 0 | +1.683 [0.834, 2.531] | 4.150 | $5.44 \times 10^{-4}$ | 0.891 | 17 |
| Average | +26 | +1.862 [0.946, 2.777] | 4.257 | $4.26 \times 10^{-4}$ | 0.914 | 18 |
| P9/P10 | 0 | +3.989 [1.952, 6.026] | 4.098 | $6.12 \times 10^{-4}$ | 0.880 | 17 |
| P9/P10 | +26 | +4.042 [1.731, 6.353] | 3.660 | $1.66 \times 10^{-3}$ | 0.786 | 16 |
| **N400, unrelated minus related, 300–500 ms** | | | | | | |
| Average | 0 | −2.957 [−3.933, −1.981] | −6.342 | $4.38 \times 10^{-6}$ | −1.361 | 18 |
| Average | +26 | −2.762 [−3.742, −1.783] | −5.903 | $1.10 \times 10^{-5}$ | −1.267 | 18 |
| P9/P10 | 0 | −7.839 [−9.534, −6.144] | −9.682 | $8.84 \times 10^{-9}$ | −2.078 | 20 |
| P9/P10 | +26 | −7.736 [−9.463, −6.008] | −9.373 | $1.48 \times 10^{-8}$ | −2.012 | 20 |

ROI uses the N170 electrodes in S1. Sign $n$ counts negative N170 and N400 or positive P3b contrasts. Average uses 30 electrodes. P9/P10 approximates a mastoid reference. Intervals use paired $t$ statistics and Hedges’ $g_z$ uses paired differences. Row tests compare conditions. All tests are two-sided and unadjusted. We added 110–150 ms after the sign reversal at 130–200 ms. Negative peaks moved from 152.34 to 125.00 ms (ROI) and 148.44 to 125.00 ms (PO8). With average reference, shifted minus original contrasts changed by +1.501 µV for the original N170 window ($p = 0.000078$), +0.179 µV for P3b ($p = 0.030$) and +0.195 µV for N400 ($p = 0.017$). With P9/P10 the shift comparisons gave $p = 0.82$ and 0.54 for P3b and N400. Baseline, electrodes and retained trials stayed fixed for P3b and N400. Only MNE-Python was used. Other toolboxes and permutation tests were not rerun.

**Supplementary Table S3:** Eyes closed (EC) minus eyes open (EO) in 109 PhysioNet participants. Normalized permutation entropy (PE) and Lempel–Ziv complexity (LZC) are dimensionless.

| ICA | Metric | Hz | EC | EO | EC − EO | 95% interval | EO > EC | $t(108)$ | Paired $p$ | $g_z$ | Rank $p$ |
|---|---|---|---|---|---|---|---|---|---|---|---|
| Yes | PE | 250 | .76562 | .79860 | −.03298 | [−.03746, −.02850] | 103 | −14.59 | $2.69 \times 10^{-27}$ | −1.388 | $1.17 \times 10^{-18}$ |
| Yes | PE | 160 | .86428 | .90042 | −.03614 | [−.04129, −.03099] | 103 | −13.91 | $8.11 \times 10^{-26}$ | −1.323 | $1.76 \times 10^{-18}$ |
| Yes | LZC | 250 | .45186 | .48280 | −.03094 | [−.03942, −.02247] | 80 | −7.24 | $6.92 \times 10^{-11}$ | −0.689 | $1.04 \times 10^{-9}$ |
| Yes | LZC | 160 | .58698 | .62079 | −.03381 | [−.04453, −.02310] | 78 | −6.26 | $8.15 \times 10^{-9}$ | −0.595 | $2.17 \times 10^{-8}$ |
| No | PE | 250 | .76640 | .79317 | −.02676 | [−.03119, −.02234] | 99 | −11.98 | $1.50 \times 10^{-21}$ | −1.139 | $1.95 \times 10^{-17}$ |
| No | PE | 160 | .86523 | .89523 | −.03000 | [−.03499, −.02502] | 99 | −11.93 | $1.93 \times 10^{-21}$ | −1.135 | $1.58 \times 10^{-17}$ |
| No | LZC | 250 | .44193 | .44686 | −.00493 | [−.01514, .00528] | 61 | −0.96 | 0.341 | −0.091 | 0.251 |
| No | LZC | 160 | .57626 | .57817 | −.00191 | [−.01422, .01040] | 55 | −0.31 | 0.759 | −0.029 | 0.620 |

EO > EC counts participants. Paired $t$ intervals, Hedges’ $g_z$ and Wilcoxon signed-rank tests use the same pairs. Tests are two-sided and unadjusted. Means and contrasts are rounded separately. All 109 participants scored higher at native 160 Hz than at upsampled 250 Hz in every state, measure and route. With ICA, EC and EO increases were 0.09866 and 0.10182 for PE and 0.13512 and 0.13799 for LZC. Without ICA they were 0.09883 and 0.10206 for PE and 0.13433 and 0.13131 for LZC. ICA was refitted. The one-sample PE lag spans 6.25 ms at 160 Hz and 4 ms at 250 Hz. Eye-state decisions at 0.05 agree. Neither rate defines a reference truth.

**Connectivity (Fig. 8f).** For one separate 60 s recording, we compared ordinary Hilbert wPLI with multitaper debiased squared wPLI. On the same short segment, the left-minus-right averages for ordinary and debiased squared estimates were −0.064 and −0.107 in alpha and +0.034 and +0.023 in beta. Edge correlations were 0.956 and 0.616. We retained all negative debiased values (12/120 alpha and 34/120 beta).

**Supplementary Table S4:** November comparisons in execution order. Each arm used three sessions per request. The AEA arm used Haiku. Controls used Haiku alone except in the Sonnet row. The lower panel breaks down the multistep comparison.

| Date (Nov) | Comparison | Primary | Per arm | Fields passed | | Complete | |
|---|---|---|---|---|---|---|---|
| | | | | AEA | Control | AEA | Control |
| 1 | ERP round 1 | Answer | 72 | 58 | 66 | 50 | 0 |
| 6 | ERP round 2 | Answer | 72 | 69 | 63 | 62 | 0 |
| 6 | ERP round 3 | Answer | 72 | 72 | 65 | 72 | 0 |
| 7 | Continuous, initial | Fields | 900 | 809 | 839 | 788 | 746 |
| 8 | Continuous, revised | Fields | 900 | 890 | 791 | 877 | 702 |
| 9 | Additional records | Fields | 60 | 57 | 52 | 57 | 44 |
| 12 | Main comparison | Fields | 300 | 299 | 272 | 294 | 248 |
| 13 | Sonnet control | Fields | 300 | 299 | 298 | 294 | 297 |
| 18 | Multistep | Complete | 72 | 55 | 47 | 45 | 42 |

ERP rounds reused 24 requests. Round 2 followed repairs. Round 3 added a dedicated program. Answer differences in points (approximate 95% intervals) were −11.11 [−22.32, −0.004], +8.33 [−3.99, 23.03] and +9.72 [1.62, 25.31]. In the round 3 control 57 passed answers, evidence and provenance but failed derivatives. In 46 control sessions the only reported validator error code was `NOT_INCLUDED`, for example for files containing ERN arrays. Another 12 also had sidecars with no matching data file.

The initial continuous round used 24 new and six earlier recordings (−3.33 [−12.25, 6.61]). Revised output handling and plans on the same 300 requests gave +11.00 [3.41, 22.89]. Line-noise controls passed 45/45, then 6/45 and 1/15 in the main study under unchanged scoring and tolerances. Ten further recordings gave +8.33 [−13.09, 38.79]. Sample entropy and channel handling changed before the main study. Sonnet added 300 sessions and reused 300 AEA deliveries. Counts cannot be pooled. An earlier 600-session paired study used complete delivery as its primary endpoint. Haiku passed 289/300 with AEA and 254/300 without it (+11.67 points [4.62, 20.52]). Result fields passed in 294/300 and 284/300 (+3.33 [−0.67, 9.14]). Sonnet without AEA passed 291/300 complete deliveries on the same requests (Haiku with AEA minus Sonnet, −0.67 [−5.72, 4.14]).

| Family | Fields | Complete | Both | AEA only | Control only | Neither |
|---|---|---|---|---|---|---|
| N400 | 23/23 | 18/21 | 16 | 2 | 5 | 1 |
| N2pc | 11/7 | 8/6 | 1 | 7 | 5 | 11 |
| Memory theta | 21/17 | 19/15 | 13 | 6 | 2 | 3 |
| All | 55/47 | 45/42 | 30 | 15 | 12 | 15 |

Each family had 24 pairs. Counts show AEA/control. Concordance concerns complete delivery. Figure 7 shows pair 068 (sub-birm01, third repetition) selected after inspection, one of two AEA-only N400 passes against five control-only passes.

**Supplementary Table S5:** Field sensitivity, coverage and estimated cost. All assigned sessions count.

**A. Field difference in percentage points, Haiku with AEA minus Haiku alone**

| Excluded families | Requests | Difference | Approximate 95% interval |
| --- | ---: | ---: | ---: |
| None | 100 | +9.00 | [2.11, 22.69] |
| 25 | 95 | +4.56 | [0.77, 10.90] |
| 24, 25, 29 | 85 | +4.31 | [0.16, 11.09] |
| 24, 25, 26, 29 | 80 | +2.50 | [−0.75, 7.95] |

Families are 24 (inference limit), 25 (line-noise ratio), 26 (alpha contrast) and 29 (phase-locking value, PLV). Post hoc exclusions address inference status, band integration, an empty operation list and naming conventions. Both arms and all repetitions remain for retained requests. Crossed intervals condition on observed sessions.

**B. Passing sessions by single-command coverage or field requirement**

| Group | Per arm | Haiku | Haiku + AEA | Sonnet |
| --- | ---: | ---: | ---: | ---: |
| Covered (74 requests) | 222 | 196/177 | 222/221 | 222/221 |
| Uncovered (26 requests) | 78 | 76/71 | 77/73 | 76/76 |
| Value, rank or category | 210 | 184/166 | 209/209 | 208/207 |
| Status and path | 60 | 59/53 | 60/55 | 60/60 |
| Status alone | 30 | 29/29 | 30/30 | 30/30 |
| All requests | 300 | 272/248 | 299/294 | 298/297 |

Cells give fields passed / complete deliveries. Coverage and requirement partition the same sessions separately. The runner passed objective checks on 74 requests (59, 5 and 10 by type). Of these, 49 were complete, 20 awaited explanation review and five awaited image review. Five plots were repeated with the original font mount. Coverage does not establish causality.

**C. Analysis usage, checks and estimated cost**

| Measure | Haiku | Haiku + AEA | Sonnet |
| --- | ---: | ---: | ---: |
| Objective delivery checks passed | 250 | 297 | 297 |
| Deliveries sent for model review | 193 | 210 | 248 |
| Thinking mode | Disabled | Disabled | `between_tools` |
| Input tokens | 5,546,624 | 13,077,366 | 5,120,263 |
| Output tokens | 453,917 | 333,844 | 307,320 |
| US$ per million input/output tokens | 0.10/0.50 | 0.10/0.50 | 2.00/10.00 |
| Total analysis cost (US$) | 0.782 | 1.475 | 13.314 |
| Per complete delivery (US$) | 0.00315 | 0.00502 | 0.04483 |

Analysis costs use recorded prices and usage with zero cache reads or writes. They exclude grading and were not reconciled to invoices.

**Supplementary Table S6:** Settings of the recorded N400 analysis (distinct from the tutorial and Fig. 7) and the auditory analysis. The N400 was replayed from raw EEG. Auditory results were checked from saved epochs.

| Choice | ERP CORE N400 (Fig. 3) | OpenNeuro ds006480 (Fig. 8a) |
| --- | --- | --- |
| Data | sub-001 through sub-020, native 1024 Hz | Version 1.0.1, twenty participants, native 1000 Hz |
| Events | Related 211/212, unrelated 221/222. All 60 per condition eligible. No behavioural filter or display shift. | Two active-control blocks (bounded by markers 111 and 118). Standard 113, target 114. Exclude 115. Keep sampling and event identities. |
| Filter | 0.1–30 Hz, 33,793 taps (about 33 s), 60 Hz notch | 0.1–30 Hz, 50 Hz notch. Split at acquisition boundaries and exclude crossing epochs. |
| Channels | PyPREP including random sample consensus. Spherical spline interpolation before 30-channel average excluding ocular channels. | Exclude acquisition reference E65 from noise detection. Interpolate before 65-channel average. Retain E65 in montage. |
| ICA | Extended Infomax at measured rank on 1–30 Hz copy, seed 42. Apply to 0.1–30 Hz data. | Extended Infomax at 99% variance on 1–30 Hz copy, seed 42. Apply approved exclusions to analysis data. |
| Review | Automatic blink exclusion requires ICLabel confidence at least 0.7 and EOG support ($z$ threshold 3). Researcher accepted ambiguous cases as proposed. | ICLabel informed review. Approve components and segments. The 30 Hz cutoff limited classification. |
| Epoch | −200 to 800 ms, baseline −200 to 0 ms | −200 to 800 ms, baseline −200 to 0 ms |
| Retention | At least 30 per condition. All 20 retained. | At least 100 standards and 30 targets. Retained 16 of 20. |
| Measurement | Unrelated minus related, CPz/Cz/Pz, 300–500 ms | Target − standard, Fz/Cz/Pz (E6/E65/E34), 300–500 ms |
| Group test | Negative tail over the specified electrodes and window. Mean −3.39 µV [−4.13, −2.65]. Cluster $p = 0.0002$. | Positive tail over the specified electrodes and window. Mean +0.870 µV [−0.353, 2.093]. Cluster $p = 0.0002$. |

Both used continuous zero-phase Hamming FIR filtering before event-locked epochs and local AutoReject after ICA correction. Tests used the listed electrodes and inclusive windows. Local AutoReject pooled conditions for ten-fold cross-validation (seed 42). Interpolation candidates were 1, 2, 4, 8, 12 and 16 channels. Consensus ran from 0 to 1 in steps of 0.1. Each cluster test used participant differences, one-sided forming level 0.05, 5,000 sign flips and seed 42. The 95% $t$ intervals refer to whole-window means. Cluster tests address connected samples and do not define exact boundaries.


\fi
\end{document}